\documentclass[11pt]{article}
\ifdefined\pdfminorversion\pdfminorversion=7\relax\fi
\usepackage{preprint}
\usepackage{amsmath,amssymb,amsthm}
\usepackage{graphicx,booktabs,array,enumerate}
\usepackage{algorithmic}
\usepackage[ruled,noline,nofillcomment]{algorithm2e}
\usepackage[backend=bibtex,bibencoding=ascii,style=authoryear,maxcitenames=2,mincitenames=1,
  uniquename=false,uniquelist=false]{biblatex}
\usepackage[colorlinks=true,linkcolor=linkink,citecolor=linkink,urlcolor=linkink,
  hyperfootnotes=false,bookmarksnumbered=true]{hyperref}
\hypersetup{
  pdftitle={Geometric Transfer Beyond a Common Feature Space: Statistical Estimation under Heterogeneous Federated Domain Generalization},
  pdfauthor={Shusen Yang, Jie Shen, Yifan Sun, Zongben Xu, Jianqing Fan},
  pdfkeywords={Feature Space Heterogeneity, Federated Estimation, Generalization Bounds, Generalized Linear Mixed-Effects Models, Information Geometry.}
}
\newtheorem{theorem}{Theorem}

\title{Geometric Transfer Beyond a Common Feature Space:\\
  Statistical Estimation under Heterogeneous\\
  Federated Domain Generalization}
\author{Shusen Yang$^{1}$ \quad Jie Shen$^{1}$ \quad Yifan Sun$^{2}$ \quad
  Zongben Xu$^{1}$ \quad Jianqing Fan$^{3}$}
\newcommand{\affiliations}{%
  $^{1}$School of Mathematics and Statistics, and National Engineering Laboratory for\\
  Big Data Analytics (NEL-BDA), Xi'an Jiaotong University, Xi'an, Shaanxi 710049, China\\[2pt]
  $^{2}$Center for Applied Statistics and School of Statistics, Renmin University of China,\\
  Beijing 100872, China\\[2pt]
  $^{3}$Department of Operations Research and Financial Engineering,\\
  Princeton University, Princeton, NJ 08544, USA}
\date{}

\begin{document}
\maketitle
\begingroup
\renewcommand{\thefootnote}{}
\footnotetext{%
  \raggedright\textit{Email addresses:} \texttt{shusenyang@mail.xjtu.edu.cn} (S. Yang),
  \texttt{sj19998@stu.xjtu.edu.cn} (J. Shen),
  \texttt{sunyifan1984@163.com} (Y. Sun),
  \texttt{zbxu@mail.xjtu.edu.cn} (Z. Xu),
  \texttt{jqfan@princeton.edu} (J. Fan).}
\endgroup

\begin{abstract}
As statistical studies span increasingly diverse populations, integrating data from multiple domains has become growing important for estimating models that generalize to unseen domains.
Estimation is difficult when data remain local and vary in both feature space and distribution.
We call this new statistical problem heterogeneous federated domain generalization (HFDG) and study it under generalized linear mixed-effects models (GLMMs), which naturally accommodate diverse responses and correlated observations.
We propose the Adaptation and Riemannian Comparison (ARC) distance, a new measure that effectively quantifies differences across heterogeneous domains on a common statistical scale.
We further develop HFDG-GLMMs, a federated algorithm that exploits heterogeneity itself as a statistical basis for generalization to unseen domains by capturing systematic variation that no single domain can reveal.
We develop a comprehensive statistical theory establishing the existence and consistency of the shared geodesic structure and its restricted Fr\'echet barycenter.
Beyond minimax rate optimality and asymptotic normality, our analysis reveals a fundamental limit on estimation accuracy imposed by the effective number of sources.
Specifically, we derive the curvature--radius bound quantifying how intrinsic model geometry affects generalization to unseen domains.
Extensive experiments with simulations and real data studies demonstrate the predictive accuracy and communication efficiency of HFDG-GLMMs.
\end{abstract}
\keywords{Feature Space Heterogeneity, Federated Estimation, Generalization Bounds, Generalized Linear Mixed-Effects Models, Information Geometry.}

\section{Introduction}

Statistical estimation increasingly draws on data from multiple different populations, institutions, and measurement platforms.
For example, consider a hospital (the target domain) seeking to predict a clinical endpoint using estimation models from other hospitals (source domains) that measure the same endpoint.
Both the source and target hospitals may serve different patient populations and collect different clinical measurements, resulting in heterogeneity in both feature spaces and data distributions (\cite{pollard2018eicu}).
A laboratory test used as a predictive feature at one source hospital is likely to be unavailable at another source hospital or at the target hospital, and even when it is available, its distribution and its association with the endpoint may vary across patient populations.
Because data privacy require each source hospital to keep its individual patient data at each source hospital, they can share only statistical summaries (\cite{duan2022heterogeneity}).
Furthermore, the target hospital is potentially unseen in advance, meaning that the estimation model  should be suitable for any potential targets.
Similar issues exist in a wide range of real-world statistical applications, such as gene expression across tissues (\cite{gtex2020atlas}) and physical activity measured by different sensors (\cite{anguita2013public}).
When source data remain local, which relationships between features and the labels generalize to a target domain that is unseen during estimation?

\begin{figure}[t]
\centering
\includegraphics[width=\linewidth]{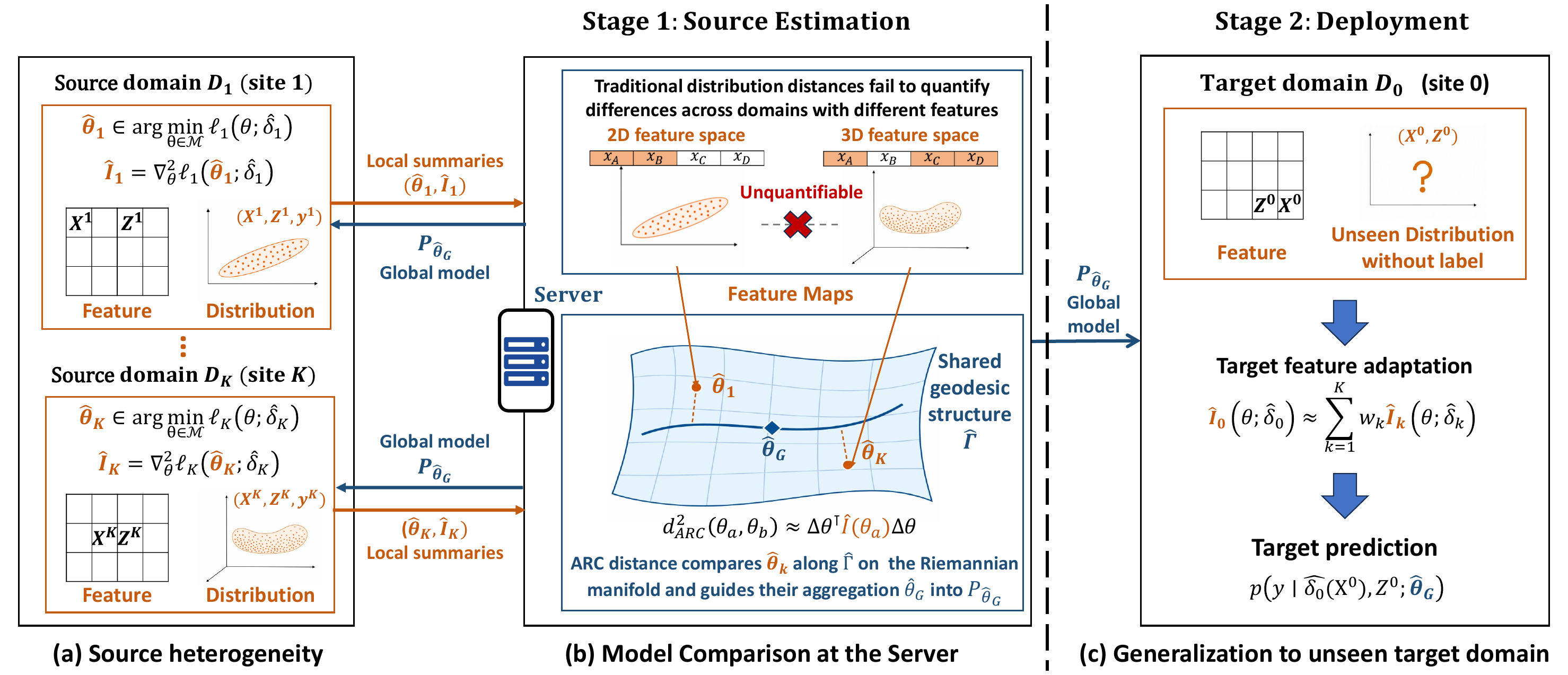}
\caption{Overview of heterogeneous federated domain generalization for GLMMs.
(a) Source domains differ in their observed feature spaces and data distributions.
Each source \(k\) retains its fixed-effect features \(X^k\), random-effect features \(Z^k\), and labels \(y^k\) locally and sends the server its adapted GLMM parameter estimate \(\widehat\theta_k\) and observed information matrix \(\widehat I_k\).
(b) The server uses local summaries to compare the fitted models by ARC distance and aggregate them at the restricted Fr\'echet barycenter \(\widehat\theta_{\mathrm G}\) on the shared geodesic structure \(\widehat\Gamma\).
(c) At deployment, the unseen target \(D_0\) uses its features \((X^0,Z^0)\) to estimate a map \(\widehat\delta_0\) by information matching, then applies the global model to predict its labels.}
\label{fig:hfdg}
\end{figure}

We call this new  statistical  estimation problem heterogeneous federated domain generalization (HFDG), where the \(K\) source domains \(D_1,\ldots,D_K\) and the unseen target domain \(D_0\)  are different in both feature spaces and data distributions, as shown in Figure~\ref{fig:hfdg}.
Our goal is to construct an estimator that is capable to generalize to the unseen target domain, which is achieved by two stages:
\begin{enumerate}
    \item[1)] Source estimation stage. Each source fits a local model and sends only statistical summaries, such as its parameter estimate and likelihood Hessian, to the server.
    The server uses these summaries to learn the shared structure and estimate a global model.
    \item[2)] Deployment stage. The target domain \(D_0\) uses only its observed features to estimate a target feature map, then applies the global model to the adapted features to predict its labels.
\end{enumerate}

The absence of target data during source estimation raises a fundamental statistical question.
Can the very heterogeneity that complicates statistical estimation across domains be exploited to improve generalization to an unseen target domain?
Returning to the hospital example, even an arbitrarily large sample from a single hospital may allow precise estimation of the associations between clinical measurements and patient outcomes but cannot reveal how these associations vary across hospitals.
The statistical value of multiple heterogeneous sources therefore extends beyond an increase in sample size.
Their heterogeneity provides an opportunity to identify systematic patterns of variation in the relationships between features and labels that can be generalized to an unseen domain.

Generalized linear mixed-effects models (GLMMs) provide a common framework to express these relationships naturally through regression parameters while using random effects to account for dependence among repeated measurements from the same patient.
In source \(k\), a feature map \(\delta_k\) transforms the observed fixed-effect features \(x\in\mathbb R^{p_k}\) into common coordinates \(u=\delta_k(x)\in\mathbb R^p\), where \(p_k\) is the number of observed fixed-effect features in source \(k\) and \(p\) is the common dimension after adaptation.
For random-effect features \(z\in\mathbb R^q\) and a cluster random effect \(b\in\mathbb R^q\), where \(q\) is common across domains, the conditional mean of the response \(Y\) satisfies
\[
g\{\mathbb E(Y\mid x,z,b)\}=\delta_k(x)^\top\beta_k+z^\top b,\qquad b\sim\mathcal N(0,\Sigma_k).
\]
The link \(g\) and response family are common across domains, while the feature distributions, regression coefficients \(\beta_k\), and random-effect covariances \(\Sigma_k\) may vary by source.
The question is how to combine information from these source GLMMs to estimate a model that generalizes to the unseen target domain.
This requires comparing the fitted models, which can be difficult even when all source models belong to the same response family.

The first challenge is how to quantify the similarity between source models when their feature spaces and data distributions are different.
For example, two hospitals may record the same number of laboratory tests but measure different quantities, so coefficients in the same position can have different meanings.
Traditional approaches to measuring distribution discrepancies, including maximum mean discrepancy, optimal transport, and adversarial methods, all rely on a common feature space or representation (\cite{gretton2012kernel,courty2017optimal,ganin2016domain}).
Without a common feature space or a specified correspondence between features, conventional measures of distributional discrepancy are generally ill-defined in HFDG.
Even when heterogeneous features are forcibly aligned in a common space, the resulting marginal distributions may coincide while the alignment distorts the associations between features and labels.
Aggregating statistically distinct source models based on this apparent similarity can introduce systematic bias, increase estimation error, and ultimately lead to negative transfer in unseen domains.

The second challenge is how to estimate the structure shared across source models when privacy constraints require individual-level data to remain local.
These privacy constraints rule out conventional likelihood-based estimation of GLMMs using pooled individual-level data.
Although distributed mixed-model methods can recover a pooled fit without sharing individual data (\cite{luo2022dlmm,tong2025colaglmm}), they require regression coefficients to have a common interpretation across domains.
When feature spaces are heterogeneous, regression coefficients in corresponding positions may represent fundamentally different effects.
This lack of correspondence prevents these methods from recovering the shared regression structure by pooling local statistical summaries alone.

For the first challenge, we propose the Adaptation and Riemannian Comparison (ARC) distance,  a new measure of similarity between source models based on information geometry  (\cite{efron1975curvature}).
Through feature adaptation, we represent the source GLMMs as points on a common Riemannian manifold whose metric is determined by the curvature of their marginal log-likelihoods.
This metric assigns greater weight to parameter changes that have larger effects on the fitted distributions.
ARC then quantifies differences between source models by the length of the shortest geodesic connecting their parameters.
For the second challenge, each source domain sends the server its fitted parameter and the Hessian of its marginal loss at that estimate.
The parameter locates the model in the common space, while the Hessian describes the local curvature around that point.
The server combines the Hessians to estimate a common information metric and uses the resulting ARC distances to learn a low-dimensional structure that captures variation across the source models.
This structure and the updated metric guide the next feature map update at each source, while individual data remain local throughout.

By solving both challenging problems, we propose HFDG-GLMMs, a federated estimation algorithm for HFDG under GLMMs.
As shown in Figure~\ref{fig:hfdg}(a), each source \(k\) fits a local GLMM for a given feature map \(\delta_k\) by minimizing its marginal negative log-likelihood per observation \(\ell_k\) over the common parameter space \(\mathcal M\).
For the estimated map \(\widehat\delta_k\), this yields the local parameter estimate \(\widehat\theta_k\) and the observed information matrix \(\widehat I_k\), given by the Hessian of \(\ell_k\) at that estimate.
The server combines the local Hessians to estimate a common information metric, which gives the quadratic approximation to squared ARC distance in Figure~\ref{fig:hfdg}(b).
Using this distance, we jointly estimate the feature maps and the shared geodesic structure by minimizing the weighted sum of squared distances from the fitted models to the structure, with a penalty on map complexity.
On the estimated structure \(\widehat\Gamma\), the server finds the point \(\widehat\theta_{\mathrm G}\) that minimizes the weighted sum of squared ARC distances to the fitted source models.
This restricted Fr\'echet barycenter gives the parameter of the global model \(P_{\widehat\theta_{\mathrm G}}\) returned to the sites.
At the deployment stage, the target domain \(D_0\) supplies only its observed features \((X^0,Z^0)\).
We estimate its map \(\widehat\delta_0\) by matching the model-implied target information matrix to the weighted source information matrices, without using target labels.
The global model then predicts from \(\widehat\delta_0(X^0)\) and \(Z^0\), following the adaptation and prediction steps in Figure~\ref{fig:hfdg}(c).
Information matching can also estimate a target-specific parameter \(\widehat\theta_0\) on the fixed structure \(\widehat\Gamma\).

Two levels of sampling determine how precisely we estimate the shared structure and its barycenter.
The sample size within each source affects its local fit, while the number of source domains limits how well we estimate variation across models.
Both sources of uncertainty enter inference on the population barycenter.
For prediction, a further question is how far the target model lies from that barycenter, even when the barycenter is estimated precisely.

\paragraph{Our contributions.}
To our knowledge, this is the first statistical formulation and solution of the federated statistical estimation problem for an unseen target domain, where both feature spaces and data distributions are different across domains.
Our contributions are as follows.

\begin{enumerate}
\item We propose the ARC distance, a new measure of domain  similarity that exploits the intrinsic geometry of statistical models to quantify differences in regression relationships across heterogeneous feature spaces.
In particular, ARC can distinguish source models with substantially different conditional distributions of the label even when their marginal feature distributions are identical.
More importantly, HFDG-GLMMs overcomes a fundamental limitation of single-source estimation by exploiting systematic variation across populations that no increase in sample size within a single source can reveal.
By capturing such variation through a shared low-dimensional geodesic structure, HFDG-GLMMs enables borrowing strength across heterogeneous domains without requiring common observed features or identical regression coefficients, providing a new statistical basis for generalization to unseen domains.

\item We develop  a comprehensive  statistical theory of estimation, inference, and generalization for GLMMs across heterogeneous domains.
We first establish what can be learned across populations whose regression parameters differ by proving the existence and consistent estimability of the shared geodesic structure and its restricted Fr\'echet barycenter.
Beyond establishing minimax rate optimality and asymptotic normality, our analysis reveals a fundamental limit of statistical estimation across domains imposed by the effective number of sources, even with arbitrarily large local samples.
More importantly, we develop the curvature--radius bound that quantifies the contribution of the intrinsic geometry of statistical models to generalization risk in unseen domains.
The bound separates source estimation error from target displacement and reveals how local curvature and model spread can amplify the effect of target displacement on excess risk.

\item We use extensive simulations and three real data studies to evaluate HFDG-GLMMs under distribution shift and feature space heterogeneity.
Across the three simulated response families, HFDG-GLMMs predicts more accurately on unseen domains than FedAvg-GLMM (\cite{mcmahan2017communication}), GroupDRO-GLMM (\cite{sagawa2020distributionally}), and Maximin-GLMM (\cite{meinshausen2015maximin}).
In addition, its confidence intervals attain near-nominal coverage, and its barycenter estimates become more accurate as the number of sources increases.
The real data studies demonstrate its effectiveness with different feature spaces.
\end{enumerate}

\subsection{Related Work}

In this subsection, we review existing work closely related to HFDG estimation.

\subsubsection{Information-Geometric Estimation}

Fisher information defines a Riemannian metric on a parametric family of distributions (\cite{efron1975curvature}).
\textcite{bhattacharya2005large} develop large-sample theory for intrinsic and extrinsic means on manifolds.
The intrinsic mean minimizes the expected squared geodesic distance to a random point on the manifold.
To characterize variation, \textcite{huckemann2011intrinsic} studies the mean geodesic of planar shapes, and \textcite{pennec2018barycentric} extends principal component analysis to manifolds using barycentric subspaces.
All these methods assume that the points under study are already represented on a common statistical manifold.
Since source models fitted to heterogeneous feature spaces require unknown feature maps to induce comparable parameters on a common manifold in HFDG, these methods are fundamentally limited in the joint estimation of the feature maps and the shared geodesic structure.

\subsubsection{Domain Generalization}

Domain generalization methods often align feature distributions across sources or seek stable associations between features and labels (\cite{zhou2022domain}).
Both approaches typically assume a common feature space or representation.
In contrast, domain adaptation uses target data to account for distribution shift (\cite{redko2019advances}).
For example, \textcite{mansour2021multiple} study how to combine several labeled source samples with a small labeled target sample.
In high-dimensional generalized linear models (GLMs), \textcite{tian2023transfer} use target data to identify informative sources, and \textcite{li2024transhdglm} develop a debiased estimator for inference on individual target regression coefficients.
For Gaussian graphical models, \textcite{wu2024latenttl} transfer information between corresponding latent subpopulations across domains.
All of above methods assume either a common feature space or representation for comparing domains, or access to target data to guide transfer.
However, neither assumption can be guaranteed during source estimation in HFDG, making these methods inapplicable for HFDG.

\subsubsection{Federated Estimation and Inference under Heterogeneity}

Federated inference often concerns a common parameter across sites with different data distributions.
\textcite{duan2022heterogeneity} construct a surrogate efficient score that allows nuisance parameters to vary by site.
Under covariate shift, \textcite{tong2025disc2o} calibrate propensity score and outcome models across sites to estimate an average treatment effect.
For mixed models, local summaries can reproduce a pooled analysis.
In one communication round, \textcite{luo2022dlmm} recover pooled estimates for linear mixed models, and \textcite{tong2025colaglmm} recover pooled penalized quasi-likelihood estimates for GLMMs.
These methods allow data distributions to vary across sites but require a common feature space and shared regression coefficients to pool local estimates.
In HFDG, however, both the observed features and their associations with the labels may vary across domains.
Constrained by the common-parameter assumption, above methods are incapable to estimate the regression structure shared across heterogeneous source models for transfer to an unseen target domain.

\section{Problem Setup}
\label{sec:problem}

After feature adaptation, two groups of source models can have the same average coefficients yet differ in which coefficients vary together.
We use a shared geodesic structure to describe this variation and define a global parameter on it.

Let \(K\) be the number of source domains and \(D_0\) the unseen target domain.
Each source domain \(D_k\), \(k=1,\ldots,K\), holds \(N_k\) observations with \(p_k\) fixed-effect features.
Feature dimensions, meanings, and distributions may vary across domains.
Write \(\mathbb P_k\) for the joint law of features and labels in source \(k\), allowing for dependence within clusters.
The expectations \(\mathbb E_{\mathbb P_k}\) and \(\mathbb E_{\mathrm{src}}\) average over data in source \(k\) and over source domains, respectively.

\subsection{Comparable Source Models}

To give the regression coefficients a common interpretation, source \(k\) maps its fixed-effect features to \(p\) common coordinates via
\begin{equation}
\delta_k:\mathbb R^{p_k}\longrightarrow\mathbb R^p,
\label{eq:feature_map}
\end{equation}
where \(p\) is the fixed-effect dimension of the adapted GLMM.
A common normalization or anchor rules out arbitrary changes of coordinates while allowing the adapted features to have different distributions.
Section~\ref{sec:method} specifies the maps, and Supplementary Assumptions~A1--A3 give the regularity conditions.

The sources share a response family, link, and random-effect specification.
Let \(\mathcal M\) denote the common parameter space, with \(\theta=(\beta,\Sigma,\varphi)\) comprising the fixed effects, random-effect covariance matrix, and dispersion, respectively.
After integrating out the random effects, we denote the law of the labels given the adapted fixed-effect features and the random-effect features by \(P_\theta\).

For a map \(\delta_k\), let \(\ell_k(\theta;\delta_k)\) denote the marginal negative log-likelihood per observation in Equation~\eqref{eq:local_marginal_likelihood}.
The induced population parameter is
\begin{equation}
\theta_k(\delta_k)
\in\arg\min_{\theta\in\mathcal M}
\mathbb E_{\mathbb P_k}\{\ell_k(\theta;\delta_k)\}.
\label{eq:induced_parameter}
\end{equation}
Maps that induce the same population parameter are equivalent for model comparison.

The ARC distance \(d\), denoted by \(d_{\mathrm{ARC}}\) in Figure~\ref{fig:hfdg}(b), is the geodesic distance on \(\mathcal M\) under the information metric in Section~\ref{subsec:geometric_representation}.
Under correct specification, the expected loss Hessian at the true parameter equals the Fisher information per observation.

\subsection{Transferable Cross-Domain Structure}

A low-dimensional geodesic patch captures systematic variation across sources while allowing individual models to deviate from it.
Let \(\theta_{\mathrm{ref}}\in\mathcal M\) anchor a geodesic patch \(\Gamma\) of dimension \(r<\dim(\mathcal M)\).
Locally, \(\Gamma=\{\operatorname{Exp}_{\theta_{\mathrm{ref}}}(Uv):v\in\mathcal V\}\), where the columns of \(U\) span \(r\) tangent directions at the anchor and \(\mathcal V\subset\mathbb R^r\) is a compact set of coordinates \(v\).
The exponential map gives the endpoint at time one of the geodesic with initial velocity \(Uv\) at \(\theta_{\mathrm{ref}}\).
The distance from \(\theta\) to the patch is
\begin{equation}
d(\theta,\Gamma)=\inf_{\gamma\in\Gamma}d(\theta,\gamma).
\label{eq:distance_to_structure}
\end{equation}
We restrict attention to a common neighborhood where geodesics and projections are well defined and nearby patches are identifiable.

For a total of \(N=\sum_{k=1}^K N_k\) observations, source \(k\) receives weight \(w_k=N_k/N\).
The tuning parameter \(\lambda\geq0\) controls the nonnegative map complexity penalty \(\operatorname{pen}(\delta_k)\).
We use stars for population optima and hats for estimates.
The population patch \(\Gamma^\star\) and maps \(\delta_k^\star\) solve
\begin{equation}
\begin{aligned}
(\Gamma^\star,\{\delta_k^\star\}_{k=1}^K)
\in\arg\min_{\Gamma,\{\delta_k\}}
\mathbb E_{\mathrm{src}}\Bigg[
\sum_{k=1}^K w_k\Big\{
d^2\{\theta_k(\delta_k),\Gamma\}
+\lambda\operatorname{pen}(\delta_k)
\Big\}\Bigg].
\end{aligned}
\label{eq:population_hfdg}
\end{equation}
We minimize over admissible patches and measurable rules assigning a map to each source distribution.
For a sampled source \(k\), the resulting population parameter is
\begin{equation}
\theta_k^\star=\theta_k(\delta_k^\star),\qquad k=1,\ldots,K.
\label{eq:population_source_parameter}
\end{equation}
The expectation in Equation~\eqref{eq:population_hfdg} makes \(\Gamma^\star\) a property of the source population.

\subsection{Transferable Parameter}

We define the global parameter \(\theta_{\mathrm G}^\star\) as the restricted Fr\'echet barycenter on \(\Gamma^\star\),
\begin{equation}
\theta_{\mathrm G}^\star
=\arg\min_{\theta\in\Gamma^\star}
\mathbb E_{\mathrm{src}}\left[
\sum_{k=1}^K w_k d^2(\theta_k^\star,\theta)
\right].
\label{eq:population_barycenter}
\end{equation}
This target lets us pool information across sources with different regression coefficients.

\section{HFDG-GLMMs}
\label{sec:method}

During source estimation, HFDG-GLMMs uses local GLMM fits to learn the feature maps, the shared geodesic structure, and its restricted barycenter.
At deployment, the target domain adapts its features with the source structure held fixed.

Source \(k\) has \(n_k\) independent clusters of sizes \(m_{ki}\), with \(N_k=\sum_i m_{ki}\).
For observation \(j\) in cluster \(i\), let \(Y_{kij}\) be the label and \(x_{kij}\in\mathbb R^{p_k}\) and \(z_{kij}\in\mathbb R^q\) the fixed- and random-effect feature vectors, respectively.
The random-effect dimension \(q\) is common across sources.
Stacking the feature vectors as rows and the observed labels as a column gives the local data \(\mathcal D_k=(X^k,Z^k,y^k)\) in Figure~\ref{fig:hfdg}(a).

Source \(k\) estimates an initial coordinate map \(A_k:\mathbb R^{p_k}\to\mathbb R^p\) from its features.
For \(\widetilde x=A_k(x)\), let \(h_{k\ell}:\mathbb R^p\to\mathbb R^p\), \(\ell=1,\ldots,d_k\), be fixed basis functions with coefficients \(a_k=(a_{k1},\ldots,a_{kd_k})^\top\).
The adapted features \(u\) and penalty are
\begin{equation}
u=\delta_k(x)=\widetilde x+\sum_{\ell=1}^{d_k}a_{k\ell}h_{k\ell}(\widetilde x),
\qquad \operatorname{pen}(\delta_k)=\|a_k\|_2^2.
\label{eq:structured_adapter}
\end{equation}
Here \(\|\cdot\|_2\) denotes the Euclidean norm.
Only the gate coefficients \(a_k\) vary during adaptation.
The simulations in Supplementary Section~\ref{sec:supp_simulation_design} use a single gate.

Let \(\mu_{kij}\) be the conditional mean of \(Y_{kij}\) given the features and the cluster random effect \(b_{ki}\in\mathbb R^q\).
With link \(g\), fixed effects \(\beta_k\in\mathbb R^p\), and covariance matrix \(\Sigma_k\in\mathbb R^{q\times q}\), we have
\begin{equation}
g(\mu_{kij})
=
\delta_k(x_{kij})^\top\beta_k
+
z_{kij}^\top b_{ki},
\qquad
b_{ki}\sim\mathcal N(0,\Sigma_k).
\label{eq:glmm_domain}
\end{equation}
Conditional on the features and \(b_{ki}\), the labels are independent with \(Y_{kij}\sim\mathrm{EF}(\mu_{kij},\varphi_k)\), where \(\mathrm{EF}\) denotes the common exponential family and \(\varphi_k\) is the dispersion parameter.
The conditional variance is \(\varphi_k V(\mu_{kij})\), where \(V\) is the family's variance function.
The source parameter is \(\theta_k=(\beta_k,\Sigma_k,\varphi_k)\), with \(\varphi_k\) fixed if the family specifies it.

For a candidate \(\theta\), write \(f_{\mathrm{EF}}\) for the conditional density or mass function and \(\phi_q(\cdot;0,\Sigma)\) for the density of \(\mathcal N(0,\Sigma)\).
Integrating out the random effects gives the marginal negative log-likelihood per observation,
\begin{equation}
\begin{aligned}
\ell_k(\theta;\delta_k)
=
-\frac{1}{N_k}
\sum_{i=1}^{n_k}
\log
\int_{\mathbb R^q}
&
\prod_{j=1}^{m_{ki}}
f_{\mathrm{EF}}
\left(
Y_{kij}
\mid
g^{-1}\left\{
\delta_k(x_{kij})^\top\beta
+
z_{kij}^\top b
\right\},
\varphi
\right)
\\
&\times
\phi_q(b;0,\Sigma)\,db.
\end{aligned}
\label{eq:local_marginal_likelihood}
\end{equation}
For a given map, the local parameter estimate solves
\begin{equation}
\widehat\theta_k(\delta_k)
\in
\arg\min_{\theta\in\mathcal M}
\ell_k(\theta;\delta_k).
\label{eq:local_profile}
\end{equation}
The population counterpart is \(\theta_k(\delta_k)\) in Equation~\eqref{eq:induced_parameter}.
For the fitted map, write \(\widehat\theta_k=\widehat\theta_k(\widehat\delta_k)\).

\begin{figure}[t]
\centering
\includegraphics[width=5in]{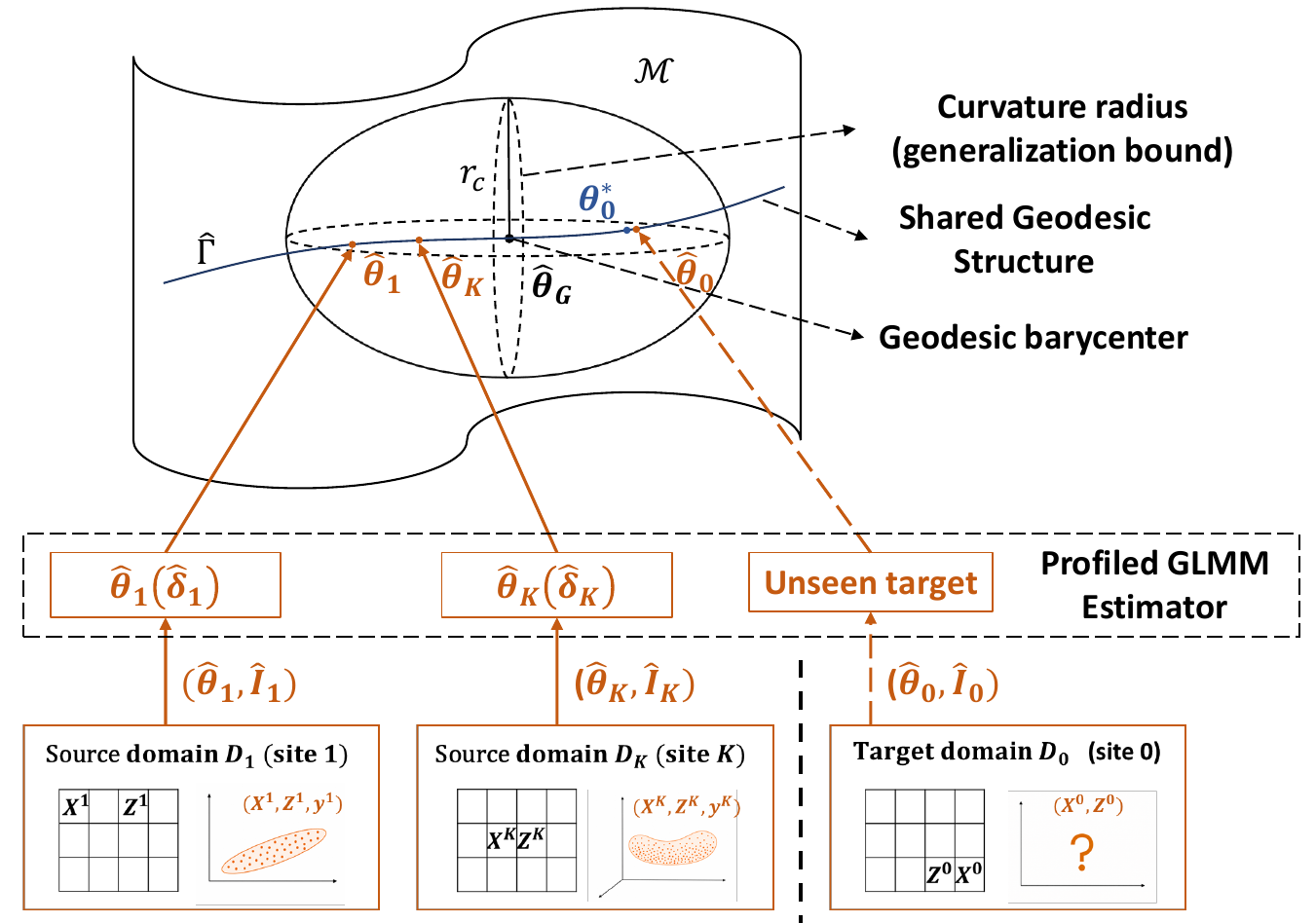}
\caption{Geometry of source estimation in HFDG-GLMMs.
Each $\widehat\theta_k(\widehat\delta_k)$ represents an adapted GLMM on the statistical manifold $\mathcal M$.
The fitted structure $\widehat\Gamma$ captures variation across source models and contains their restricted Fr\'echet barycenter $\widehat\theta_{\mathrm G}$, labeled \emph{Geodesic barycenter}.
The target oracle $\theta_0^\star$ minimizes risk in the unseen domain.}
\label{fig:hfdg_architecture}
\end{figure}

\subsection{Information Geometry of the Adapted Models}
\label{subsec:geometric_representation}

To measure how the marginal loss varies with \(\theta\), we use the expected Hessian \(I_k(\theta)\) in each source and the population information matrix \(I(\theta)\),
\begin{equation}
I_k(\theta)
=\mathbb E_{\mathbb P_k}
  \{\nabla_\theta^2\ell_k(\theta;\delta_k)\},
  \qquad
I(\theta)
=\mathbb E_{\mathrm{src}}
 \left[\sum_{k=1}^K w_k I_k(\theta)\right].
\label{eq:common_metric}
\end{equation}
Here \(\nabla_\theta^2\) denotes the Hessian in common local coordinates, and the dependence on the maps is implicit.
Under A1, \(I(\theta)\) defines a Riemannian metric on \(\mathcal M\) with geodesic distance \(d\).

We estimate \(I_k(\theta)\) and \(I(\theta)\) by the observed information matrices
\begin{equation}
\widehat I_k(\theta;\delta_k)
=
\nabla_\theta^2
\ell_k(\theta;\delta_k),
\qquad
\widehat I(\theta)
=
\sum_{k=1}^K
w_k\widehat I_k(\theta;\delta_k).
\label{eq:empirical_metric}
\end{equation}
For nearby points \(\theta_a,\theta_b\) in a common chart, write \(\Delta\theta=\theta_b-\theta_a\) as in Figure~\ref{fig:hfdg}(b).
The local approximation is
\begin{equation}
d^2(\theta_a,\theta_b)
\approx
\Delta\theta^\top
\widehat I(\theta_a)
\Delta\theta.
\label{eq:local_metric}
\end{equation}
Thus source models can be far apart in ARC distance even when the adapted features have identical marginal distributions.
In the estimation criteria below, we write \(d\) for the ARC distance and use Equation~\eqref{eq:local_metric} to approximate its square numerically.

\subsection{HFDG-GLMMs Estimation}
\label{subsec:hfdg_glmms_estimator}

Since the position of each source model depends on its feature map, we first estimate the maps and the shared geodesic patch jointly by
\begin{equation}
\left(
\widehat\Gamma,
\{\widehat\delta_k\}_{k=1}^K
\right)
\in
\arg\min_{\Gamma,\{\delta_k\}}
\left[
\sum_{k=1}^K
w_k
d^2
\left\{
\widehat\theta_k(\delta_k),
\Gamma
\right\}
+
\lambda
\sum_{k=1}^K
w_k\operatorname{pen}(\delta_k)
\right].
\label{eq:step1}
\end{equation}
As Figure~\ref{fig:hfdg_architecture} illustrates, the first term penalizes departures from the patch while allowing the fitted models to vary along it.
The second controls map complexity.

We then estimate the global parameter by the restricted Fr\'echet barycenter on \(\widehat\Gamma\),
\begin{equation}
\widehat\theta_{\mathrm G}
=
\arg\min_{\theta\in\widehat\Gamma}
\sum_{k=1}^K
w_k
d^2(\widehat\theta_k,\theta).
\label{eq:step2}
\end{equation}

\subsection{Federated Implementation}
\label{subsec:federated_optimization}

In Algorithm~\ref{alg:hfdg-glmms}, superscripts \((t)\) index iterations, starting at \(t=0\).
The server sends the current patch \(\Gamma^{(t)}\) and information matrix \(\widehat I^{(t)}\) to each source.
Using this matrix in Equation~\eqref{eq:local_metric}, source \(k\) updates its map over candidates \(\delta\) of the form in Equation~\eqref{eq:structured_adapter},
\begin{equation}
\delta_k^{(t+1)}
\in
\arg\min_{\delta}
\left[
w_k
\left[
d^2
\left\{
\widehat\theta_k(\delta),
\Gamma^{(t)}
\right\}
+
\lambda
\operatorname{pen}(\delta)
\right]
\right].
\label{eq:update_delta}
\end{equation}
The source then refits its GLMM and evaluates the Hessian at the new estimate.
\begin{equation}
\widehat\theta_k^{(t+1)}
=
\widehat\theta_k
\left\{
\delta_k^{(t+1)}
\right\}.
\label{eq:update_theta}
\end{equation}
\begin{equation}
\widehat I_k^{(t+1)}
=
\nabla_\theta^2
\ell_k
\left(
\widehat\theta_k^{(t+1)};
\delta_k^{(t+1)}
\right).
\label{eq:update_local_metric}
\end{equation}
The pair \((\widehat\theta_k^{(t+1)},\widehat I_k^{(t+1)})\) is the local summary in Figure~\ref{fig:hfdg}(a), which omits the iteration index.
The server averages the matrices and updates the patch.
\begin{equation}
\widehat I^{(t+1)}
=
\sum_{k=1}^K
w_k
\widehat I_k^{(t+1)}.
\label{eq:update_metric}
\end{equation}
\begin{equation}
\Gamma^{(t+1)}
\in
\arg\min_{\Gamma}
\sum_{k=1}^K
w_k
d^2
\left(
\widehat\theta_k^{(t+1)},
\Gamma
\right).
\label{eq:update_structure}
\end{equation}
At convergence, \(\widehat I_k=\widehat I_k(\widehat\theta_k;\widehat\delta_k)\), whereas \(\widehat I(\theta)\) in Equation~\eqref{eq:empirical_metric} evaluates all Hessians at a common \(\theta\).
Assumption~A1 controls the approximation error in the updates.
Block or low-rank approximations can reduce transmission costs.
The server returns the global model \(P_{\widehat\theta_{\mathrm G}}\) after solving Equation~\eqref{eq:step2}.

\begin{algorithm}[t]
\caption{HFDG-GLMMs}
\label{alg:hfdg-glmms}
\begin{minipage}{\dimexpr\linewidth-36pt\relax}
\begin{algorithmic}[1]
\small
\STATE \textbf{Input:} Data \(\{\mathcal D_k\}\), patch dimension \(r\), weights \(w_k=N_k/N\), penalty \(\lambda\).
\STATE \textbf{Initialize:} Source maps \(\{\delta_k^{(0)}\}\), patch \(\Gamma^{(0)}\), and information matrix \(\widehat I^{(0)}\).
\FOR{\(t=0,1,2,\ldots\) until convergence}
  \STATE Server broadcasts \(\Gamma^{(t)}\) and \(\widehat I^{(t)}\).
  \FOR{\(k=1,\ldots,K\) in parallel}
    \STATE Source \(k\) updates \(\delta_k^{(t+1)}\) by
    \eqref{eq:update_delta}, then \(\widehat\theta_k^{(t+1)}\)
    by \eqref{eq:update_theta}.
    \STATE Source \(k\) computes \(\widehat I_k^{(t+1)}\) by
    \eqref{eq:update_local_metric} and sends
    \((\widehat\theta_k^{(t+1)},\widehat I_k^{(t+1)})\).
  \ENDFOR
  \STATE Server updates \(\widehat I^{(t+1)}\) by
  \eqref{eq:update_metric} and \(\Gamma^{(t+1)}\) by
  \eqref{eq:update_structure}.
\ENDFOR
\STATE Set \(\widehat\Gamma\), \(\{\widehat\delta_k\}\), and \(\{\widehat\theta_k\}\) to their converged values and compute \(\widehat\theta_{\mathrm G}\) by \eqref{eq:step2}.
\STATE \textbf{Output:} \(\widehat\Gamma\) and
\(\widehat\theta_{\mathrm G}\).
\end{algorithmic}
\end{minipage}
\end{algorithm}

\subsection{Deployment to an Unseen Target Domain}
\label{subsec:target_deployment}

At deployment, \(D_0\) supplies only the feature matrices \(X^0,Z^0\), with rows \(x_{0ij}^\top,z_{0ij}^\top\) for observation \(j\) in cluster \(i\).
The \(n_0\) clusters have sizes \(m_{0i}\) totaling \(N_0=\sum_i m_{0i}\).
The map \(\delta_0:\mathbb R^{p_0}\to\mathbb R^p\) adapts the \(p_0\) fixed-effect features and leaves the \(q\) random-effect features unchanged.
For a candidate target map \(\delta\) and \(\theta\in\widehat\Gamma\), let \(\ell_{0i}(\theta;\delta)\) be the marginal negative log-likelihood of cluster \(i\) before normalization.
Since target labels are unavailable, we average over their conditional law \(P_\theta\) given the features.
This expectation \(\mathbb E_\theta\) gives the target information matrix
\begin{equation}
\widehat I_0(\theta;\delta)
=\frac{1}{N_0}\sum_{i=1}^{n_0}
\mathbb E_\theta\!\left[
\nabla_\theta^2\ell_{0i}(\theta;\delta)
\mid\{x_{0ij},z_{0ij}\}_{j=1}^{m_{0i}}
\right].
\label{eq:target_feature_fisher}
\end{equation}
With the fitted source maps fixed, we estimate the target map \(\widehat\delta_0\) and location \(\widehat\theta_0\) by matching \(\widehat I_0(\theta;\delta)\) to \(\widehat I(\theta)\) at the same \(\theta\),
\begin{equation}
(\widehat\delta_0,\widehat\theta_0)
\in
\arg\min_{\delta,\,
          \theta\in\widehat\Gamma}
\Bigg[
\left\|
\widehat I(\theta)^{-1/2}
\left\{
\widehat I_0(\theta;\delta)
-
\widehat I(\theta)
\right\}
\widehat I(\theta)^{-1/2}
\right\|_F^2
+
\lambda\operatorname{pen}(\delta)
\Bigg].
\label{eq:target_deployment}
\end{equation}
Here \(\|\cdot\|_F\) is the Frobenius norm and \(\widehat I(\theta)^{-1/2}\) the symmetric inverse square root of the source information matrix.
In Figure~\ref{fig:hfdg}(c), \(p(y\mid\widehat\delta_0(X^0),Z^0;\widehat\theta_{\mathrm G})\) denotes the predictive density or mass of the target labels \(y\) under the global model, with \(\widehat\delta_0\) applied row by row.
The same map also permits prediction at \(\widehat\theta_0\in\widehat\Gamma\).

\section{Theoretical Results}
\label{sec:theore}

HFDG-GLMMs estimates how regression relationships vary across domains.
We distinguish the effects of sampling sources and sampling clusters within each source.
For \(K\) independent source domains with fixed sample sizes \(N_k\) and weights \(w_k=N_k/N\), the effective number of sources is \(K_{\mathrm{eff}}=(\sum_k w_k^2)^{-1}\).
We fix the patch dimension \(r\) and bound the number of gate coefficients per source in Equation~\eqref{eq:structured_adapter}.

Let \(d\) be the population ARC distance at the optimal feature maps and \(d_H\) the corresponding Hausdorff distance between patches.
For \(\theta_k^\star=\theta_k(\delta_k^\star)\), define
\begin{equation}
\begin{aligned}
R_\Gamma&=d_H^2(\widehat\Gamma,\Gamma^\star),\qquad
R_{\theta_{\mathrm G}}=d^2(\widehat\theta_{\mathrm G},\theta_{\mathrm G}^\star),\\
R_\delta&=\sum_k w_k d^2\{\theta_k(\widehat\delta_k),\theta_k^\star\},
\qquad \mathcal E=R_\Gamma+R_\delta+R_{\theta_{\mathrm G}}.
\end{aligned}
\label{eq:total_error}
\end{equation}
Evaluating the fitted maps at the population level isolates adaptation error in \(R_\delta\).

\paragraph{Regularity conditions.}
We study the locally identified solution of Equations~\eqref{eq:step1}--\eqref{eq:step2} under the following conditions, detailed in Supplementary Section~\ref{sec:proofs}.
\begin{enumerate}
\item[(A1)] The information metric has a smooth finite-dimensional representation and is uniformly positive definite.
Projections onto the patch are locally unique.
\item[(A2)] In identified coordinates the population criterion has uniformly positive second variation locally.
The restricted barycenter is interior with nonsingular Hessian.
\item[(A3)] The local fits and gate scores are smooth, and the gate Hessians and profiled Jacobian have uniformly bounded inverses.
\item[(A4)] Independent clusters yield centered local fluctuations with conditional second and fourth moments of orders \(N_k^{-1}\) and \(N_k^{-2}\).
\item[(A5)] Source sizes are noninformative, and the computed solution meets the localization and numerical accuracy conditions in the supplement.
\item[(A6)] No source dominates, the influence covariances converge, and bias and numerical error are negligible at the source sampling scale.
\item[(A7)] The target risk is smooth in normal coordinates at the patch anchor, and sectional curvature is bounded above on a common geodesically convex normal ball.
\end{enumerate}

\subsection{Existence and Consistency}

Each source estimates its own gate, while all sources contribute to the shared geodesic structure.
We define the adaptation and total error scales by
\begin{equation}
\varepsilon_\delta^2=\sum_k w_k/N_k=K/N,\qquad
a_{N,K}=\varepsilon_\delta^2+K_{\mathrm{eff}}^{-1}+N^{-1}.
\label{eq:rate_condition}
\end{equation}
We let \(\min_k N_k\) and \(K_{\mathrm{eff}}\) tend to infinity.

\begin{theorem}[Existence and consistency]
\label{thm:structure}
Under A1--A5, the population criterion has a unique local minimizer in the identified neighborhood, and the corresponding restricted Fr\'echet barycenter exists.
If the numerical residual vanishes in probability,
\begin{equation}
R_\Gamma\xrightarrow{p}0,\qquad R_\delta\xrightarrow{p}0,\qquad
R_{\theta_{\mathrm G}}\xrightarrow{p}0.
\label{eq:component_consistency}
\end{equation}
\end{theorem}
Theorem~\ref{thm:structure} shows that HFDG-GLMMs consistently estimates the shared structure and the global parameter even when all sources have different regression coefficients.

\subsection{Componentwise Convergence Rates and Minimax Bounds}

For a class \(\mathcal P\) satisfying A1--A5 uniformly, we define the minimax risks for the individual components and the total loss by
\[
\mathfrak R_j=\inf_{\widehat T_j}\sup_{P\in\mathcal P}\mathbb E_P R_j,\qquad
\mathfrak R=\inf_{\widehat T}\sup_{P\in\mathcal P}\mathbb E_P\mathcal E.
\]
The infima range over estimators of component \(j\) and of the full configuration, respectively.
Expectations include both levels of sampling, and \(c,C>0\) are independent of \(K\) and \(N\).

\begin{theorem}[Lower bounds]
\label{thm:lower}
Suppose \(cN/K\le N_k\le CN/K\) and \(\mathcal P\) satisfies Conditions L1--L2 in the supplement.
Then
\begin{equation}
\mathfrak R_\delta\ge cK/N,\qquad
\mathfrak R_\Gamma\ge c/K,\qquad
\mathfrak R_{\theta_{\mathrm G}}\ge c/K.
\label{eq:component_lower_bounds}
\end{equation}
In particular,
\begin{equation}
\mathfrak R\ge c\,a_{N,K}.
\label{eq:lower_total}
\end{equation}
\end{theorem}
Theorem~\ref{thm:lower} reveals a fundamental limit on estimation across domains.
Larger local samples improve estimation of the feature maps, but even exact knowledge of the local models leaves only \(K\) independent draws from the source population.
The \(1/K\) lower bounds for the shared structure and barycenter thus persist even with access to all individual records.

\begin{theorem}[Upper bounds and optimality]
\label{thm:upper}
Under A1--A5, let \(\eta\) bound the root mean square residual in Equation~\eqref{eq:num_residual} and set \(b_{N,K}=K_{\mathrm{eff}}^{-1}+N^{-1}+(K/N)^2+\eta^2\).
Then, uniformly over \(\mathcal P\),
\begin{equation}
\mathbb E_P(R_\Gamma+R_{\theta_{\mathrm G}})\le C b_{N,K},
\qquad
\mathbb E_P R_\delta\le C(K/N+b_{N,K}).
\label{eq:coupled_component_rates}
\end{equation}
If \(\eta^2=O(a_{N,K})\), then
\begin{equation}
\sup_{P\in\mathcal P}\mathbb E_P\mathcal E\le C a_{N,K},
\qquad \mathcal E=O_p(a_{N,K}).
\label{eq:upper_expected_risk}
\end{equation}
If, in addition, the conditions of Theorem~\ref{thm:lower} hold, HFDG-GLMMs attains the minimax rate \(K/N+1/K\) for total loss.
\end{theorem}

Joint estimation allows the source models to borrow strength through the shared structure.
For the maps, averaging squared local errors gives the term \(K/N\).
For the shared parameters, averaging centered local errors reduces their variance to order \(\sum_k w_k^2/N_k=1/N\).
The squared bias from the second-order terms contributes \((K/N)^2\) to the risk.
At fixed \(N\) and equal source sizes, increasing \(K\) reduces the contribution of source sampling but leaves fewer records per gate.

\paragraph{Structural approximation.}
Let \(b_{\mathrm{str}}^2\) measure the discrepancy between the population solution and an ideal configuration using the loss in Equation~\eqref{eq:total_error}.
The triangle inequality bounds the loss relative to this ideal by
\begin{equation}
\mathcal E_{\rm ideal}\le 2\mathcal E+2b_{\mathrm{str}}^2
=O_p(a_{N,K}+b_{\mathrm{str}}^2)
\label{eq:misspecified_rate}
\end{equation}
under the numerical accuracy condition of Theorem~\ref{thm:upper}.
Thus the bound separates structural approximation error from estimation error.

\subsection{Asymptotic Normality}

To account for uncertainty in the maps and the shared structure, we profile the gates and jointly linearize the estimating equations for the shared parameters.

\begin{theorem}[Asymptotic normality]
\label{thm:normal}
Under A1--A6, let \(h\) be a fixed, twice continuously differentiable vector functional of the barycenter.
Write \(Z_N\) and \(Z_K\) for the normalized contributions of local estimation and source sampling, respectively, defined in the supplement.
Then
\begin{equation}
h(\widehat\theta_{\mathrm G})-h(\theta_{\mathrm G}^\star)
=N^{-1/2}Z_N+K_{\mathrm{eff}}^{-1/2}Z_K
+O_p(K/N+K_{\mathrm{eff}}^{-1}+\eta).
\label{eq:two_scale_expansion}
\end{equation}
The joint limit is
\begin{equation}
(Z_N^\top,Z_K^\top)^\top
\ \Rightarrow\ \mathcal N\{0,\operatorname{diag}(\Omega_N,\Omega_K)\},
\label{eq:two_scale_clt}
\end{equation}
where \(\Omega_N,\Omega_K\) are the limiting covariance matrices of the two influences.
In particular,
\[
\sqrt{K_{\mathrm{eff}}}\{h(\widehat\theta_{\mathrm G})-h(\theta_{\mathrm G}^\star)\}\Rightarrow\mathcal N(0,\Omega_K).
\]
\end{theorem}
Conditional centering makes the two influences uncorrelated.
Since \(K_{\mathrm{eff}}\le K=o(N)\), \(K_{\mathrm{eff}}\) governs precision for contrasts with positive variance across domains.
For equal source sizes, A6 requires \(N/K\) to grow faster than \(\sqrt K\).
With zero variance across domains, inference at rate \(\sqrt N\) requires an \(o_p(N^{-1/2})\) remainder.

\subsection{Generalization to an Unseen Target}

For a fixed target map, let \(L_0\) denote expected prediction loss in the unseen domain and \(\theta_0^\star\) its interior minimizer.
We measure target displacement and model spread by
\begin{equation}
\Delta=d(\theta_0^\star,\theta_{\mathrm G}^\star),\qquad
\rho=\max_{0\le k\le K}d(\theta_k^\star,\theta_{\mathrm G}^\star).
\label{eq:geometric_spread}
\end{equation}
Let \(R\) be the largest ARC distance from \(\theta_{\mathrm{ref}}\) to the source parameters, barycenter, and target oracle.
Then \(R\le d(\theta_{\mathrm{ref}},\theta_{\mathrm G}^\star)+\rho\).
On the normal ball of radius \(r_c\), let \(B\) bound the risk Hessian in the anchor coordinates and let \(\kappa\ge0\) bound sectional curvature from above.

\begin{theorem}[Curvature--radius bound]
\label{thm:curv_shift}
Under A1 and A7, with \(R<r_c\) and \(\sqrt\kappa r_c<\pi/2\),
\begin{equation}
L_0(\theta_{\mathrm G}^\star)-L_0(\theta_0^\star)
\le \tfrac B2\, C_\kappa(R)\Delta^2,\qquad
C_\kappa(R)=\left(\frac{\sqrt\kappa R}{\sin(\sqrt\kappa R)}\right)^2,
\label{eq:generalization_bound}
\end{equation}
where \(C_\kappa(R)=1\) when \(\kappa R^2=0\).
\end{theorem}
Theorem~\ref{thm:curv_shift} quantifies how local curvature and model spread can amplify the effect of target displacement on excess risk.
For small \(\kappa R^2\), \(C_\kappa(R)=1+\kappa R^2/3+O(\kappa^2R^4)\).
Combining this result with Theorem~\ref{thm:upper} gives
\begin{equation}
L_0(\widehat\theta_{\mathrm G})-L_0(\theta_0^\star)
=O_p\{b_{N,K}+C_\kappa(R)\Delta^2\}.
\label{eq:overall_generalization}
\end{equation}
The source estimation error vanishes as \(b_{N,K}\to0\), while target displacement enters the bound even for a known barycenter.
The supplement quantifies the additional error from estimating the target map with unlabeled features.

\section{Experimental Results}
\label{sec:exp}

We examine how feature adaptation and restricted aggregation affect prediction in unseen domains.
All feasible methods use labeled source data for estimation and only target features at deployment.
We reserve target labels for evaluation, as detailed in Supplementary Section~\ref{sec:supp_exp}.

We compare HFDG-GLMMs with three aggregation methods.
FedAvg-GLMM weights estimates by sample size (\cite{mcmahan2017communication}), GroupDRO-GLMM minimizes the largest source risk (\cite{sagawa2020distributionally}), and Maximin-GLMM uses maximin weights (\cite{meinshausen2015maximin}).
We abbreviate the four methods as HFDG, FedAvg, GroupDRO, and Maximin.
Two ablations isolate the roles of adaptation and aggregation.
Distribution alignment matches marginal feature moments across sources, while direct pooling averages the adapted parameters without the geodesic constraint.
Best Single Source is an oracle that uses target labels to select a source.

\subsection{Simulation Studies}
\label{sec:simulation_studies}

We vary the amount of information within and across sources to study the errors in Theorem~\ref{thm:upper}.
In the main design, each of \(K=8\) sources has \(n_k=256\) clusters of common size \(m_{ki}=m=8\).
The GLMM has \(p=8\) adapted fixed-effect features and one random intercept, so \(q=1\).
Dispersion \(\tau=0.5\) controls variation across sources on a patch of dimension \(r=2\).
Observed features differ in meaning and in how they combine the underlying variables.
Each source estimates a Cholesky factor and one gate coefficient.

We use 100 paired replications per family with independently drawn target domains.
Supplementary Sections~\ref{sec:supp_simulation_design} and~\ref{sec:supp_comparison_methods} detail the design and implementation.

\paragraph{Statistical inference and prediction.}
We assess the joint distribution of the clustered responses by the target marginal negative log-likelihood (log score) and the predicted response mean by its mean squared error (MSE).
Lower values indicate better prediction.

\begin{table}[t]

\centering\small
\renewcommand{\arraystretch}{1.0}
\caption{Target prediction for \(K=8\) sources with \(n_k=256\) clusters of size \(m=8\) and \(\tau=0.5\).
Entries are means over 100 paired replications with Monte Carlo standard errors (MCSEs) in parentheses.
MSE refers to the predicted response mean.}
\label{tab:simulation_main}
\resizebox{0.94\textwidth}{!}{%
\begin{tabular}{@{}llcc@{}}
\toprule
Family & Method & Target log score & Prediction MSE \\
\midrule
Gaussian & HFDG-GLMMs & 0.337 (0.015) & 0.183 (0.014) \\
& HFDG (no geodesic) & 0.352 (0.016) & 0.214 (0.018) \\
& HFDG (distribution alignment) & 0.565 (0.019) & 0.543 (0.030) \\
& FedAvg-GLMM & 0.406 (0.017) & 0.239 (0.014) \\
& GroupDRO-GLMM & 0.376 (0.008) & 0.255 (0.015) \\
& Maximin-GLMM & 0.464 (0.015) & 0.339 (0.021) \\
\addlinespace
Binomial & HFDG-GLMMs & 4.663 (0.014) & 0.00708 (0.00050) \\
& HFDG (no geodesic) & 4.674 (0.016) & 0.00724 (0.00057) \\
& HFDG (distribution alignment) & 4.849 (0.019) & 0.01894 (0.00109) \\
& FedAvg-GLMM & 4.681 (0.014) & 0.00831 (0.00052) \\
& GroupDRO-GLMM & 4.712 (0.010) & 0.01176 (0.00066) \\
& Maximin-GLMM & 4.710 (0.010) & 0.01134 (0.00073) \\
\addlinespace
Poisson & HFDG-GLMMs & 11.840 (0.024) & 3.697 (0.349) \\
& HFDG (no geodesic) & 11.892 (0.030) & 3.790 (0.354) \\
& HFDG (distribution alignment) & 12.391 (0.044) & 7.359 (0.536) \\
& FedAvg-GLMM & 11.878 (0.025) & 4.674 (0.450) \\
& GroupDRO-GLMM & 11.921 (0.023) & 12.907 (4.860) \\
& Maximin-GLMM & 11.919 (0.027) & 5.774 (0.586) \\
\bottomrule
\end{tabular}}
\end{table}

In Table~\ref{tab:simulation_main}, HFDG-GLMMs achieves the lowest mean log score and prediction MSE in all three response families.
The mean log scores are 0.337, 4.663, and 11.840 for Gaussian, binomial, and Poisson responses, respectively.
Both methods that use fitted GLMMs to guide adaptation outperform distribution alignment on both measures.
With the maps fixed, restricted aggregation lowers the mean log scores by 0.015, 0.011, and 0.052 relative to direct pooling.
The corresponding MSEs fall from 0.214 to 0.183, from 0.00724 to 0.00708, and from 3.790 to 3.697.

For inference, reflection symmetry in a separate design sets \(\beta_{1,\star}\), the first fixed-effect coefficient of \(\theta_{\mathrm G}^\star\), to zero.
To account for the joint uncertainty in the maps and shared structure described in Theorem~\ref{thm:normal}, we omit each of the eight sources in turn and refit the model.
The 95\% jackknife intervals in Supplementary Section~\ref{sec:supp_inference_prediction} use a Student-\(t\) critical value with seven degrees of freedom.

\begin{figure}[t]
\centering
\includegraphics[width=0.92\textwidth]{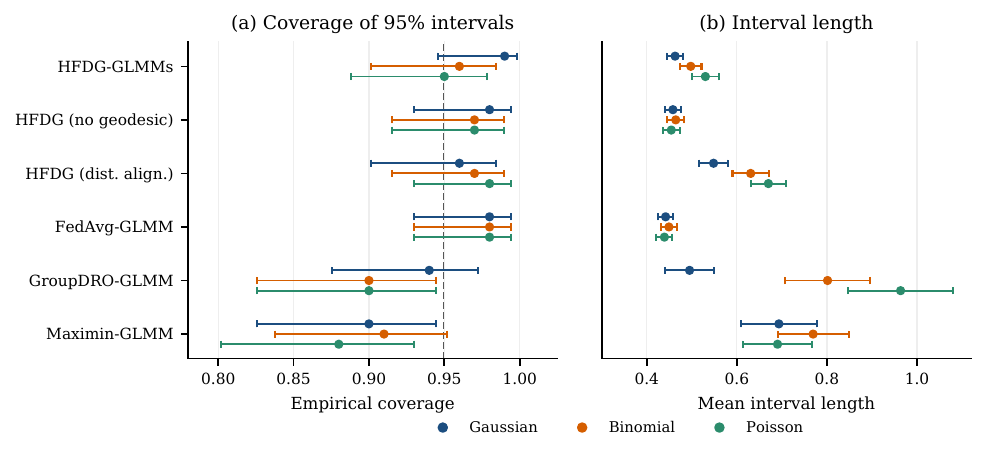}
\caption{Inference for \(\beta_{1,\star}=0\) under the symmetric design.
Panel (a) shows 95\% jackknife coverage over 100 replications, with 95\% Wilson intervals and the nominal level (dashed).
Panel (b) shows mean interval length with 95\% Monte Carlo \(t\)-intervals.}
\label{fig:statistical_inference}
\end{figure}

Figure~\ref{fig:statistical_inference} shows that the 95\% intervals for HFDG-GLMMs cover the true coefficient in 99\%, 96\%, and 95\% of the Gaussian, binomial, and Poisson replications, respectively.
Mean lengths of 0.463, 0.498, and 0.530 are shorter in each family than those for distribution alignment, GroupDRO-GLMM, and Maximin-GLMM.
In each family, HFDG-GLMMs achieves at least 95\% empirical coverage and ranks first on both prediction measures.

\paragraph{Effect of heterogeneity.}
Figure~\ref{fig:simulation_heterogeneity} summarizes the Gaussian designs in Supplementary Table~\ref{tab:simulation_design}.
Equal source sizes give \(N=K n_k m\) and \(K_{\mathrm{eff}}=K\).

\begin{figure}[t]
\centering
\includegraphics[width=0.90\textwidth]{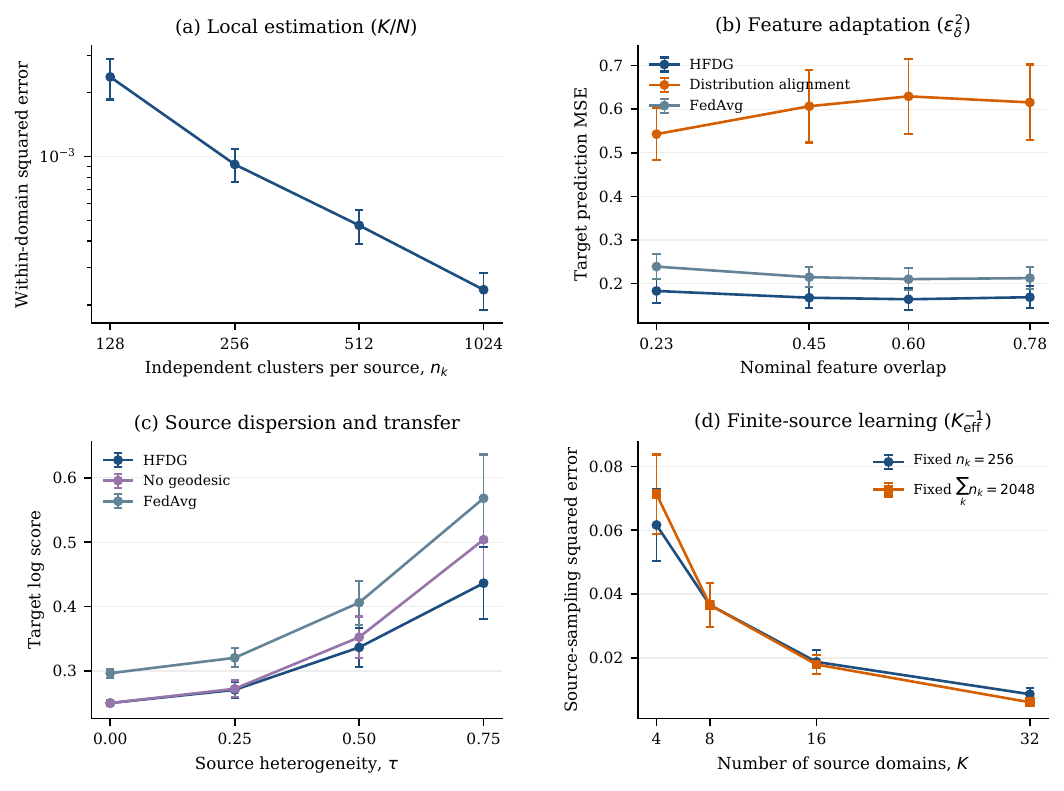}
\caption{Gaussian sensitivity experiments.
Panels (a)--(d) show local squared error, prediction MSE, target log score, and squared error due to source sampling.
The scales \(K/N\), \(\varepsilon_\delta^2\), and \(K_{\mathrm{eff}}^{-1}\) correspond to local fitting, adaptation, and source sampling.
Bars show 95\% Monte Carlo \(t\)-intervals around means over 100 replications.}
\label{fig:simulation_heterogeneity}
\end{figure}

In Figure~\ref{fig:simulation_heterogeneity}(a), increasing the number of clusters per source from 128 to 1024 reduces local squared error from 0.00237 to 0.000236 and target MSE from 0.178 to 0.168.
More precise local fits do not change the population target displacement in Equation~\eqref{eq:overall_generalization}.
Increasing cluster size from 4 to 12 lowers the Gaussian log score from 0.409 to 0.310.

Figure~\ref{fig:simulation_heterogeneity}(b) shows how target MSE varies with nominal feature overlap, the fraction of distinct feature names shared by two sources.
As overlap varies from 0.231 to 0.778, target MSE ranges from 0.164 to 0.183 for HFDG-GLMMs and from 0.543 to 0.629 for distribution alignment.
The adaptation loss \(R_\delta\) measures discrepancies between the induced models.

Increasing \(\tau\) from 0 to 0.75 changes both the model spread and the target displacement in Theorem~\ref{thm:curv_shift}.
Over this range, the MSE of HFDG-GLMMs rises from 0.0130 to 0.357.
In Figure~\ref{fig:simulation_heterogeneity}(c), restricted aggregation and direct pooling yield nearly identical log scores at \(\tau=0\).
At \(\tau=0.75\), restricted aggregation lowers the mean log score by 0.0676, with a 95\% Monte Carlo interval of [0.0568, 0.0785].

With 256 clusters per source, the squared error due to source sampling in Figure~\ref{fig:simulation_heterogeneity}(d) falls from 0.0616 to 0.00866 as \(K\) increases from 4 to 32.
Even with the total fixed at 2048 clusters, the barycenter error falls from 0.0884 to 0.0175 while the local error rises from 0.000897 to 0.00129.
This tradeoff reflects the distinct roles of \(N\) and \(K_{\mathrm{eff}}\) in Theorem~\ref{thm:upper}.
HFDG-GLMMs yields lower MSE than distribution alignment at every overlap level studied, and its advantage over direct pooling is greatest at \(\tau=0.75\).

\paragraph{Communication efficiency.}
In the Gaussian experiment, each source uploads sufficient statistics once.
We count 64-bit values as in Supplementary Section~\ref{sec:supp_communication}.

\begin{figure}[t]
\centering
\includegraphics[width=0.90\textwidth]{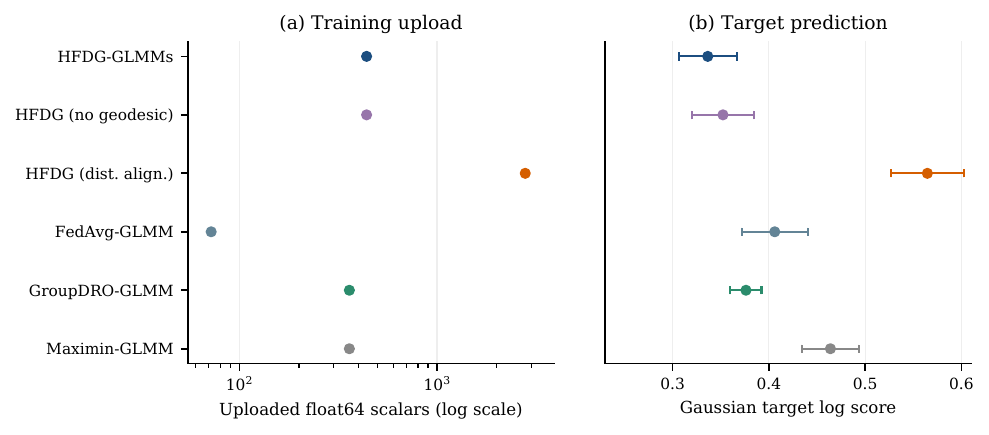}
\caption{Communication and prediction in the main Gaussian experiment.
Panel (a) gives the total number of 64-bit values uploaded to the server, and panel (b) gives mean target log scores with 95\% Monte Carlo \(t\)-intervals over 100 replications.}
\label{fig:simulation_communication}
\end{figure}

Figure~\ref{fig:simulation_communication}(a) compares uploads across eight sources.
HFDG-GLMMs and direct pooling each transmit 440 values, or 3520 bytes, compared with 72 values for FedAvg-GLMM, 360 each for GroupDRO-GLMM and Maximin-GLMM, and 2792 for distribution alignment.
HFDG-GLMMs uses 15.8\% of the upload for distribution alignment.

As Figure~\ref{fig:simulation_communication}(b) shows, restricted aggregation lowers the mean log score from 0.352 to 0.337 using the same cross-products as direct pooling.
The corresponding scores for FedAvg-GLMM and distribution alignment are 0.406 and 0.565.
HFDG-GLMMs thus achieves the lowest mean log score with the same upload as direct pooling and 84.2\% less than distribution alignment.

\subsection{Real-Data Studies}
\label{sec:real_data}

We hold out one tissue, intensive care unit (ICU) type, or Census region at a time.
We fit special GLMMs and use source data for preprocessing and tuning.
At deployment, we adapt the target features as described in Section~\ref{subsec:target_deployment}.

\begin{table}[t]
\centering
\footnotesize
\renewcommand{\arraystretch}{1.03}
\caption{Prediction loss in held-out domains (MSE for GTEx and log loss for eICU and MEPS).
Entries are means across folds with standard errors in parentheses.
Boldface marks the lowest mean among feasible methods.
Best Single Source uses target labels.}
\label{tab:real_data}
\begin{tabular}{lccc}
\toprule
Method & GTEx v8 & eICU demo & MEPS HC-243\\
\midrule
\multicolumn{4}{l}{\textit{Feasible procedures}}\\
FedAvg-GLMM & 0.9625 (0.1262) & 0.2884 (0.0176) & 0.3675 (0.0076)\\
GroupDRO-GLMM & 1.5249 (0.1478) & 0.3079 (0.0101) & 0.3676 (0.0077)\\
Maximin-GLMM & 1.0979 (0.1146) & 0.2914 (0.0144) & 0.3680 (0.0078)\\
HFDG (distribution alignment) & 0.9534 (0.1258) & 0.2691 (0.0141)
& 0.3675 (0.0077)\\
HFDG (no geodesic) & 0.9625 (0.1262) & 0.2722 (0.0139)
&0.3677 (0.0076)\\
HFDG-GLMMs & \textbf{0.9441 (0.1243)} & \textbf{0.2666 (0.0139)}
& \textbf{0.3674 (0.0076)} \\
\midrule
\multicolumn{4}{l}{\textit{Target-oracle benchmark}}\\
Best Single Source & 0.8737 (0.1103) & 0.2693 (0.0137) & 0.3679 (0.0077)\\
\bottomrule
\end{tabular}
\end{table}

Using the Genotype-Tissue Expression (GTEx) v8 atlas, we predict median expression for 6,000 genes in each of eight tissues (\cite{gtex2020atlas}).
Expression in ten reference tissues provides common features whose associations with the label may vary across tissues.

We use 2,520 stays from the eICU Collaborative Research Database demo (\cite{johnson2021eicudemo}) to predict in-hospital mortality across eight ICU types with at least 40 eligible stays each.
Patient populations and recording systems vary, and each unit type records 21--25 of the 25 candidate features on the first day.

The 2022 Medical Expenditure Panel Survey (MEPS HC-243) uses a common questionnaire for 22,431 people across four Census regions (\cite{meps2022hc243}).
We use demographic, socioeconomic, insurance, and health information to predict whether annual emergency room expenditures are positive.

\begin{figure}[t]
\centering
\includegraphics[width=\linewidth]{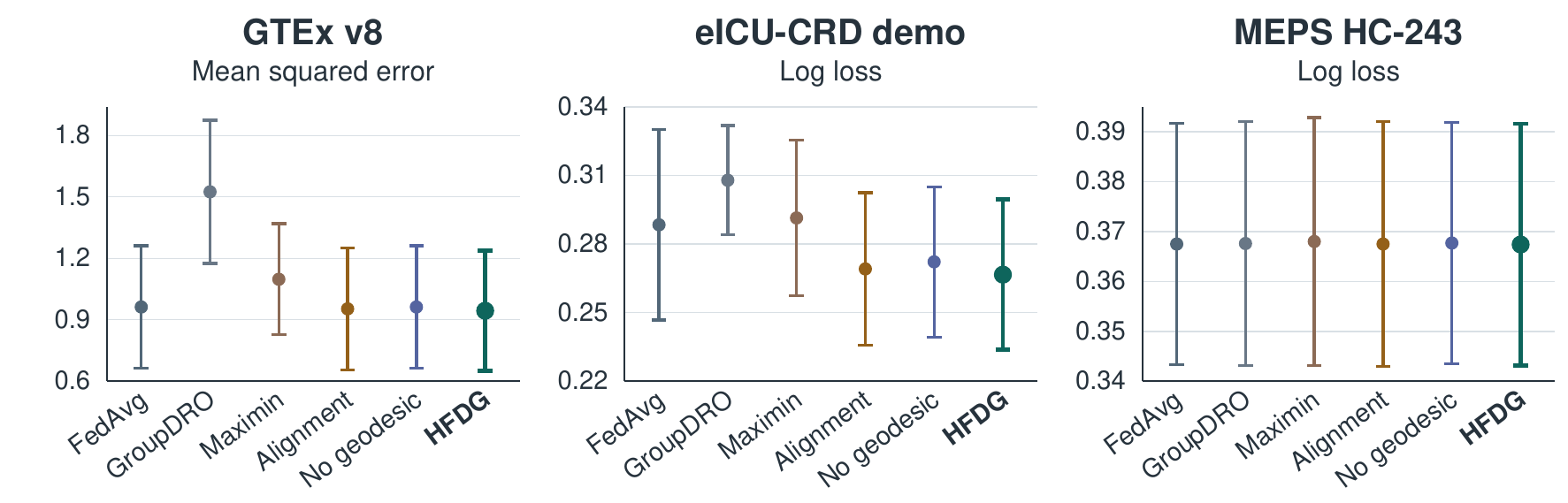}
\caption{Prediction loss across held-out domains for the feasible procedures.
Points are fold means, and intervals are descriptive 95\% Student-\(t\) intervals calculated from the standard errors in Table~\ref{tab:real_data}.
Alignment denotes distribution alignment.}
\label{fig:real_data}
\end{figure}

HFDG-GLMMs has the lowest mean prediction loss among feasible methods in all three studies, as shown in Table~\ref{tab:real_data} and Figure~\ref{fig:real_data}.
Supplementary Section~\ref{sec:supp_real_data} gives details.

In GTEx, restricting aggregation to the shared geodesic structure reduces MSE from 0.9625 for direct pooling to 0.9441.
Since all tissues share the same features, the improvement illustrates the value of learning how regression coefficients vary across tissues.

The largest relative reduction in loss over FedAvg-GLMM occurs in eICU, where both feature spaces and data distributions differ across ICU types.
HFDG-GLMMs reduces mean log loss by 7.6\%, from 0.2884 to 0.2666, and increases the area under the receiver operating characteristic curve (AUC) from 0.7212 to 0.7504.
Notably, HFDG-GLMMs achieves a lower mean log loss than Best Single Source, even though the latter uses target labels for model selection.
This comparison illustrates the benefit of borrowing strength across ICU types.
Mean log loss varies by only 0.0004 across three measurement availability thresholds, indicating stable prediction as the panels change.

In MEPS, each fold has only three source regions.
Even with so few sources, HFDG-GLMMs achieves the lowest mean log loss of 0.3674 and the highest mean AUC of 0.6918 among feasible methods.

\section{Conclusion}
\label{sec:conc}
Heterogeneity itself can help statistical models generalize to unseen domains.
Multiple sources reveal how regression relationships vary across domains.
ARC measures this variation on a common statistical scale even when observed features differ.
HFDG-GLMMs learns a shared geodesic structure to borrow strength across domains without pooling individual data or assuming identical regression coefficients.

Larger local samples improve source estimates, but the effective number of independent sources limits the precision of the estimated population barycenter.
The curvature--radius bound shows how local curvature and model spread can amplify the effect of target displacement on excess risk even when the barycenter is estimated precisely.
HFDG-GLMMs improved prediction in all three simulated response families and achieved the lowest mean prediction loss among feasible methods in all three applications.

\section*{Acknowledgments}
The authors gratefully acknowledge the National Key Research and Development Program of China under Grant 2022YFA1004100, and the National Natural Science Foundation of China under Grants U21A6005, and 62172329.

\begingroup
\emergencystretch=3em
\renewcommand*{\bibfont}{\small\raggedright}
\printbibliography[heading=bibintoc]
\endgroup

\clearpage
\fancyhead[R]{\small Supplementary Material}
\renewcommand{\theHtable}{supp.\arabic{table}}
\renewcommand{\theHfigure}{supp.\arabic{figure}}
\renewcommand{\theHequation}{supp.\arabic{equation}}
\section{Supplementary Material}
\label{sec:supp}
\renewcommand{\thetable}{S\arabic{table}}
\renewcommand{\thefigure}{S\arabic{figure}}
\renewcommand{\theequation}{S\arabic{equation}}
\setcounter{table}{0}

\setcounter{figure}{0}
\setcounter{equation}{0}

We give the assumptions and proofs for Section~\ref{sec:theore} and the details of the simulations and real data studies in Section~\ref{sec:exp}.

\subsection{Proofs of the Theoretical Results}
\label{sec:proofs}

We profile the gate coefficients to obtain a fixed number of estimating equations for the shared geodesic structure, the information metric, and the restricted barycenter.
These equations separate the variation due to sampling domains from the variation due to fitting a GLMM within each domain.

\subsubsection{Local coordinates and assumptions}

\paragraph{A1. Geometry of the adapted models.}
We use a common chart on \(\mathcal M\) with free coordinates for the covariance and dispersion parameters.
For source \(k\), let \(s_k\) collect the population marginal loss, the feature moments used to construct \(A_k\), and the quantities needed to evaluate the information metric.
Write \(\widehat s_k\) for their empirical counterparts.
For gate coefficients \(a\) and the corresponding map \(\delta_k\), the population and sample fits are \(\vartheta(s_k,a)=\theta_k(\delta_k)\) and \(\vartheta(\widehat s_k,a)=\widehat\theta_k(\delta_k)\), respectively.
For a generic source \(s\), let \(T(s,a)\) denote the coefficients of its information field.
Within these proofs, \(A,U,g\) denote the profiled gate, estimating function, and patch parameterization, respectively.

We represent the common information field in Equation~\eqref{eq:common_metric} by \(I_m(\theta)\), where \(m\) has fixed dimension and
\[
m=\mathbb E_{\rm src}T(s,a(s)),\qquad
\widehat m=\sum_k w_k T(\widehat s_k,\widehat a_k).
\]
A5 accounts for the error in the estimating equations when this representation is approximate.
The eigenvalues of \(I_m(\theta)\) are uniformly bounded above and away from zero, and its derivatives through order three are uniformly bounded in the common neighborhood.
We evaluate the Hessian in the specified chart and transform it as a bilinear form under changes of coordinates.
Recomputing the Hessian after a nonlinear transformation adds a term involving the score, which vanishes at a stationary point.

After removing rotations of the basis, write \(G(u,m)\) for the patch with coordinates \(u\) and \(g(u,m,v)\) for the point on this patch with coordinate \(v\).
The information metric induces the ARC distance \(d_m\).
In the common neighborhood, nearest points on the patch are unique and squared distances to the patch are smooth.
We assume that \(G\) and \(g\) are Lipschitz, with Hausdorff distance for \(G\).
Throughout the risk analysis we use the population distance \(d=d_{m^\star}\), which is uniformly equivalent to Euclidean distance in the compact chart.

\paragraph{A2. Local identification and existence.}
Define the per-source loss and the population objective by
\begin{equation}
\begin{aligned}
q(s,a,u,m)&=d_m^2\{\vartheta(s,a),G(u,m)\}+\lambda\|a\|^2,\\
Q(a,u)&=\mathbb E_{\rm src}q\{s,a(s),u,m(a)\},\qquad
m(a)=\mathbb E_{\rm src}T\{s,a(s)\}.
\end{aligned}
\label{eq:supp_population_Q}
\end{equation}
In \(Q\), the measurable rule \(a\) assigns gate coefficients \(a(s)\) to each source.
We restrict \(u\) and the admissible gates to closed, bounded, convex neighborhoods in identified coordinates.
The gate rule is square integrable under the source law and satisfies the constraints at each source.
We set unused coordinates to zero when gate dimensions differ and fix any coordinate that affects neither the fit nor the metric at its minimum-penalty value.

On this local set, assume \(Q\) is continuous and its second variation in direction \((e,f)\) satisfies
\begin{equation}
D^2Q[(e,f),(e,f)]\ge c\{\mathbb E_{\rm src}\|e(s)\|^2+\|f\|^2\}.
\label{eq:supp_quadratic_margin}
\end{equation}
The Hessian of the restricted Fr\'echet criterion in the compact convex \(v\)-chart is bounded below by \(c\,\mathrm{Id}\).
At every boundary candidate we assume a feasible direction of strictly negative first variation, with the pointwise solutions uniformly separated from the boundary.
The anchor fixes the coordinates, and the lower bound in Equation~\eqref{eq:supp_quadratic_margin} identifies the directions of variation.

\paragraph{A3. Profiling the local equations.}
For a multiplier \(\xi\) with the same dimension as \(m\), define
\[
\mathcal L(s,a,u,m,\xi)=q(s,a,u,m)+\xi^\top\{T(s,a)-m\}.
\]
Let \(x=(u,m,\xi,v)\) be the vector of shared coordinates.
Near the population solution \(x^\star\), the local gate equation \(\mathcal L_a=0\) has an interior solution \(a=A(s,x)\) with \(\mathcal L_{aa}\succeq c\,\mathrm{Id}\).
Subscripts denote partial derivatives, with gradients written as columns.
For
\[
F(s,a,u,m,v)=\tfrac12 d_m^2\{\vartheta(s,a),g(u,m,v)\},
\]
define the profiled score
\begin{equation}
U(s,x)=
\left.
\begin{pmatrix}
q_u\\ T-m\\ q_m-\xi\\ F_v
\end{pmatrix}
\right|_{a=A(s,x)},\qquad
J=\mathbb E_{\rm src}D_x U(s,x^\star).
\label{eq:profiled_system}
\end{equation}
The first three rows determine the shared patch and information metric after we profile the gates.
The final row determines the restricted barycenter on that patch.
We assume that \(J^{-1}\) is uniformly bounded and that the local fits and \(A,T,U,g\) have bounded first and second derivatives in the common neighborhood.
In addition, \(U\) is bounded, and the Lagrangian and restricted loss have bounded, Lipschitz second derivatives.
For inference, the first-order expansion of \(D_x U\) in the source input has a uniformly quadratic remainder.
A5 specifies the probability bounds for exceptions to these local conditions.
We use Euclidean norms for vectors and the corresponding operator norms for derivatives.

In this derivative calculation, \(l(s,\theta,a)\) denotes the marginal loss in Equation~\eqref{eq:local_marginal_likelihood} and \(H=l_{\theta\theta}\) its Hessian at the fit.
With uniformly positive \(H\), implicit differentiation gives
\[
D_a\vartheta=-H^{-1}l_{\theta a},\qquad
D_s\vartheta[e]=-H^{-1}D_s l_\theta[e],\qquad
D_x A=-\mathcal L_{aa}^{-1}\mathcal L_{ax}.
\]
Replacing \(\mathcal L_{ax}\) by \(D_s\mathcal L_a\) gives \(D_s A\).
Substitution into Equation~\eqref{eq:profiled_system} accounts for uncertainty in the local GLMM fits and the estimated information metric.
When the feature normalization is estimated, we evaluate the population loss at the fitted normalization and gate.
This evaluation is Lipschitz in the normalization summaries and gate coefficients, and the eigenvalues of estimated covariance matrices stay in a compact subset of \((0,\infty)\).

\paragraph{A4. Sampling within a source.}
Conditional on the source inputs, clusters are independent within and across sources.
Write \(e_k=\widehat s_k-s_k=N_k^{-1}\sum_{i=1}^{n_k}e_{ki}\), where \(e_{ki}\) is the centered contribution of cluster \(i\) to the input before division by \(N_k\).
Nonlinear functions of sample moments are applied after forming this average.
With a norm controlling the loss and its required derivatives, assume
\begin{equation}
\mathbb E(e_k\mid s_k)=0,\qquad
\mathbb E(\|e_k\|^j\mid s_k)\le C N_k^{-j/2},\quad j=2,4.
\label{eq:local_input_moments}
\end{equation}
For a finite vector of averages, bounded cluster sizes and uniformly bounded fourth moments give Equation~\eqref{eq:local_input_moments}.
Independence and centering leave only single-index and paired-index terms in the fourth moment expansion, with total contribution bounded by \(C(n_k+n_k^2)/N_k^4\).
For loss functions, the same moment conditions apply in the norm controlling their derivatives.

\paragraph{A5. Sampling across sources and numerical error.}
Conditional on the noninformative source sizes, the \(s_k\) are independent draws from a common law.
The constants in A1--A4 hold uniformly over \(\mathcal P\).
For the computed shared coordinates \(\widehat x\) and gates \(\widehat a_k\), let
\begin{equation}
\begin{aligned}
\widehat U(x)&=\sum_k w_k U(\widehat s_k,x),\\
E_{\rm num}^2&=\|\widehat U(\widehat x)\|^2+
  \sum_k w_k\|\widehat a_k-A(\widehat s_k,\widehat x)\|^2 .
\end{aligned}
\label{eq:num_residual}
\end{equation}
We take \(\widehat\Gamma=G(\widehat u,\widehat m)\) and \(\widehat\theta_{\mathrm G}=g(\widehat u,\widehat m,\widehat v)\).
Lemma~S2 gives a unique local root in a fixed ball about \(x^\star\) with probability tending to one.
Let \(\mathcal A\) be the event that the algorithm selects this local branch and the smoothness bounds hold.
For consistency and inference, assume \(\Pr(\mathcal A^c)=o(1)\).
Consistency requires \(E_{\rm num}=o_p(1)\), and the rate and inference results use \(\mathbb E(E_{\rm num}^2\mathbf 1_{\mathcal A})\le\eta^2\).
For expected risk we further assume bounded loss on \(\mathcal A^c\) and \(\Pr(\mathcal A^c)\le C\{K_{\rm eff}^{-1}+N^{-1}+(K/N)^2+\eta^2\}\).
The exact local solution has \(E_{\rm num}=0\).

\emph{Numerical accuracy.}
We can bound the residual using the computed gates.
Let \(r_x\) denote the weighted average of the four rows in Equation~\eqref{eq:profiled_system} evaluated at these gates.
Write \(r_{a,k}=\mathcal L_a(\widehat s_k,\widehat a_k,\widehat u,\widehat m,\widehat\xi)\), with \(\widehat\xi\) equal to the weighted average of \(q_m\) at these fits.
On a convex gate neighborhood with the Hessian bound of A3, strong monotonicity gives \(\|\widehat a_k-A(\widehat s_k,\widehat x)\|\le c^{-1}\|r_{a,k}\|\).
Lipschitz continuity of the four rows in the gate and Cauchy--Schwarz then yield
\[
 E_{\rm num}^2\le C\left(\|r_x\|^2+\sum_k w_k\|r_{a,k}\|^2\right).
\]
The joint gate score is \(q_a+T_a^\top\xi\).
When an update holds the metric fixed, the gate residual includes the term \(T_a^\top\xi\), which vanishes for a metric independent of the maps.
For Hessians with Lipschitz constant \(L\), the difference between the weighted Hessians evaluated at the local fits and at a common \(\theta\) is bounded by \(L\sum_k w_k\|\widehat\theta_k-\theta\|\).
A Taylor expansion about coincident endpoints gives errors of orders \(O(\|\Delta\theta\|^3)\) and \(O(\|\Delta\theta\|^2)\) for the quadratic approximation to squared ARC distance and its endpoint derivative, respectively.
At fixed model separation, these errors can persist after the iterates converge.
Equation~\eqref{eq:num_residual} incorporates their effects on the estimating equations together with the stopping error.

\paragraph{A6. Conditions for inference.}
Assume
\[
\sqrt{K_{\rm eff}}\,\max_k w_k\longrightarrow0,\qquad
\sqrt{K_{\rm eff}}\,(K/N+\eta)\longrightarrow0.
\]
For \(V_k=D_sU(s_k,x^\star)[e_k]\), suppose the covariance matrices
\[
N\sum_k w_k^2\mathbb E(V_kV_k^\top),\qquad
\operatorname{Var}\{U(s,x^\star)\}
\]
converge to finite matrices and the derivative multiplying them in the proof of Theorem~\ref{thm:normal} converges.
The fourth moment bounds in A4 yield the Lindeberg condition used in the proof of Theorem~\ref{thm:normal}.

\paragraph{A7. Target risk in the anchor chart.}
Let \(o=\theta_{\mathrm{ref}}\).
The ball of radius \(r_c\) at \(o\) is normal and geodesically convex, with sectional curvature at most \(\kappa\ge0\) and \(\sqrt\kappa r_c<\pi/2\).
It contains the parameters in Theorem~\ref{thm:curv_shift} with a fixed interior margin.
For a fixed target feature map, let \(L_0\) denote expected prediction loss in the target population, with interior minimizer \(\theta_0^\star\).
In an orthonormal frame at \(o\), the Euclidean Hessian of \(f(v)=L_0(\operatorname{Exp}_o v)\) is bounded above by \(B\,\mathrm{Id}\) on the tangent ball.
For comparisons across target maps, we impose these conditions uniformly over the maps under consideration.

\subsubsection{Proof of Theorem~\ref{thm:structure}}

\paragraph{Existence and the population equations.}
The admissible local set in A2 is complete in the product of the \(L^2\) gate norm and the Euclidean patch norm.
Let \(y_j=(a_j,u_j)\) be a minimizing sequence and let \(Q_{\min}\) be the infimum.
Integrating the second variation along each segment gives
\[
\tfrac c8\|y_i-y_j\|^2
\le \tfrac12\{Q(y_i)+Q(y_j)\}-Q\{(y_i+y_j)/2\}
\le \tfrac12\{Q(y_i)+Q(y_j)\}-Q_{\min}.
\]
The right side tends to zero, so the minimizing sequence is Cauchy and converges to a minimizer by completeness and continuity.
Applying the same inequality to any two minimizers proves uniqueness.
Compactness and positive second variation in the \(v\)-chart give the unique restricted Fr\'echet barycenter.

At the optimum put \(\xi^\star=\mathbb E_{\rm src}q_m\).
Differentiating \(m(a)\) along an arbitrary bounded gate perturbation \(e\) gives \(\mathbb E_{\rm src}(T_a e)\).
Thus the first variation of \(Q\) in this direction equals
\(\mathbb E_{\rm src}\{(q_a+T_a^\top\xi^\star)^\top e\}\).
Since it vanishes for every such \(e\), the gate equation holds almost surely.
Differentiation in \(u\), the definition of \(m\), and minimization in \(v\) now give \(\mathbb E_{\rm src}U(s,x^\star)=0\).
For the sample criterion, we divide the gate equation at source \(k\) by \(w_k>0\) and substitute the fitted gates into the shared equations.
The resulting system has fixed dimension as \(K\) increases.

\paragraph{Lemma S1. Fluctuations at the population solution.}
Put \(l=K/N\) and \(s_{\rm eff}=K_{\rm eff}^{-1/2}\).
Under A1--A5, with \(U_k=U(s_k,x^\star)\),
\begin{equation}
\widehat U(x^\star)=\sum_k w_k U_k+\sum_k w_k V_k+W,\qquad
\mathbb E\|W\|^2\le C l^2 .
\label{eq:supp_block_score}
\end{equation}
The squared \(L^2\) norms of the first two sums are bounded by \(C s_{\rm eff}^2\) and \(C/N\), respectively.

\emph{Proof.}
Taylor expansion of \(U(\widehat s_k,x^\star)\) in its first argument bounds the remainder by \(C\|e_k\|^2\).
By the triangle inequality in \(L^2\) and A4,
\[
(\mathbb E\|W\|^2)^{1/2}
\le C\sum_k w_k(\mathbb E\|e_k\|^4)^{1/2}
\le C\sum_k w_k/N_k=Cl.
\]
For local bounds, we use smooth bounded extensions on the working sets and account for the exceptional event separately under A5.
Independence and centering give the variance bound for the source sum.
For the within-source sum, \(\mathbb E(V_k\mid s_k)=0\) gives
\[
\mathbb E\Big\|\sum_k w_k V_k\Big\|^2
=\sum_k w_k^2\mathbb E\|V_k\|^2
\le C\sum_k w_k^2/N_k=C/N.
\]
Conditional centering also makes the two sums uncorrelated.
For the local fits, the uniform Lipschitz bound gives
\begin{equation}
\mathbb E\sum_k w_k\sup_a
 d^2\{\vartheta(\widehat s_k,a),\vartheta(s_k,a)\}
\le C\sum_k w_k\mathbb E\|e_k\|^2\le CK/N .
\label{eq:supp_profile_mse}
\end{equation}
Taking the supremum over the admissible gates in the local chart makes the bound valid for the estimated gates.
\(\square\)

\paragraph{Lemma S2. Stability of the local root.}
There is a fixed ball \(\mathcal B\) about \(x^\star\) in which the sample equation has a unique root with probability at least \(1-C(s_{\rm eff}^2+N^{-1}+l^2)-\Pr(\mathcal A^c)\).
For a computed solution in this ball on \(\mathcal A\),
\begin{equation}
\|\widehat x-x^\star\|
\le 2\|J^{-1}\|\{\|\widehat U(x^\star)\|+E_{\rm num}\}.
\label{eq:supp_root_bound}
\end{equation}

\emph{Proof.}
The derivative error at \(x^\star\) is bounded by
\[
\Big\|\sum_k w_k\{D_xU(s_k,x^\star)-J\}\Big\|+
 C\sum_k w_k\|e_k\|.
\]
The first term has second moment at most \(C s_{\rm eff}^2\).
The fourth moment of the second is at most \(C(\sum_k w_k/\sqrt{N_k})^4\le C l^2\) by A4 and Cauchy--Schwarz.
Choose a radius \(t>0\) small enough that the uniform second derivative bound times \(t\|J^{-1}\|\) is at most \(1/4\).
With the stated probability, Markov's inequality and Lemma~S1 give
\[
\sup_{x\in\mathcal B}\|\mathrm{Id}-J^{-1}D_x\widehat U(x)\|\le 1/2,
\qquad \|J^{-1}\widehat U(x^\star)\|\le t/2.
\]
Hence \(x\mapsto x-J^{-1}\widehat U(x)\) maps the closed ball into itself and is a contraction.
Comparing its values at \(\widehat x\) and \(x^\star\) proves Equation~\eqref{eq:supp_root_bound}.
\(\square\)

\paragraph{Local optimality.}
The multiplier equation enforces the information constraint.
Ordering the first three profiled equations as \(q_u,q_m-\xi,T-m\) and the coordinates as \(u,m,\xi\) gives a symmetric Jacobian, the Hessian of the profiled Lagrangian.
Indeed, if \(D_a\) is the gate Hessian block, \(E\) the mixed block and \(D_x\) the remaining block before profiling, the reduced matrix is \(D_x-E^\top D_a^{-1}E\).
Here the gate inner product uses the source law or the empirical weights.

Let \(d_m^{\rm par}\) denote the dimension of the vector \(m\).
At the population optimum the constrained Hessian is positive on the kernel of the linearized constraint by A2.
The constraint has full row rank because its derivative in \(m\) is \(-\mathrm{Id}\).
In coordinates separating this kernel from the constraint variation \(c_1\), completing the square in the kernel leaves a quadratic form \(c_1^\top B_1 c_1+2\xi_1^\top c_1\) for some symmetric \(B_1\) and multiplier increment \(\xi_1\).
Shifting \(\xi_1\) by \(B_1c_1/2\) shows that this block has exactly \(d_m^{\rm par}\) negative directions and no zero eigenvalue.
Eliminating the positive gate block preserves the number of negative eigenvalues.
By Lemma~S2 and A3, the empirical profiled matrix at the local root converges to its population counterpart and hence has the same number of negative eigenvalues with probability tending to one.
Reinstating the gate block and reversing the constraint decomposition gives a positive definite empirical Hessian on the feasible directions.
The Hessian in \(v\) is also positive definite by A2 and continuity.
Thus the exact root gives a strict local minimum at each estimation step.

\paragraph{Consistency.}
Lemmas~S1--S2 give \(\widehat x-x^\star=o_p(1)\), hence convergence of the patch and barycenter by A1.
For the maps, let \(r_k=\widehat a_k-A(\widehat s_k,\widehat x)\).
The gate decomposition
\[
\widehat a_k-a_k^\star
=r_k+\{A(\widehat s_k,\widehat x)-A(s_k,\widehat x)\}
+\{A(s_k,\widehat x)-A(s_k,x^\star)\}
\]
and A3 imply
\begin{equation}
R_\delta\le C\left\{E_{\rm num}^2+\sum_k w_k\|e_k\|^2+
\|\widehat x-x^\star\|^2\right\}.
\label{eq:supp_delta_component}
\end{equation}
The middle term includes the error from estimating the feature normalization and has expectation \(O(l)\).
Since \(l=K/N\to0\), all three terms converge to zero in probability, proving Theorem~\ref{thm:structure}.
\(\square\)

\subsubsection{Proof of Theorem~\ref{thm:lower}}

\paragraph{Condition L. Local variation in the source population.}
L1 describes variation in the optimal feature maps, and L2 relates variation in the source law to the shared geodesic structure and its barycenter.
The conditions may hold at different laws in \(\mathcal P\), with constants and neighborhoods uniform in sample size.
The estimators have access to all observed data, while the population inputs \(s_k\) remain latent.

\emph{L1. Variation in the optimal feature maps.}
At some law in \(\mathcal P\), a source belongs with probability at least \(\pi_0>0\) to a regular subpopulation indexed by \((t,z)\).
Conditional on the nuisance index \(z\), the scalar \(t\) has density bounded below on a fixed interval \(J_0\) of positive length.
Write \(P_{t,z}^{(k)}\) for the law of all observed data at site \(k\) conditional on the indices.
For nearby \(t,t'\) in this interval, assume
\begin{equation}
{\rm KL}(P_{t,z}^{(k)},P_{t',z}^{(k)})\le C N_k|t-t'|^2,
\label{eq:gate_kl}
\end{equation}
where \({\rm KL}\) denotes Kullback--Leibler divergence.
For independent clusters, suppose the expected negative log density of cluster \(i\) has zero derivative at the true parameter and second derivative bounded by \(C m_{ki}\) on \(J_0\).
A Taylor expansion for each cluster followed by summation gives Equation~\eqref{eq:gate_kl}.

For a candidate map \(\delta\) let \(L_{t,z}(\delta)\) be its squared induced-parameter loss in this source, as in \(R_\delta\).
Assume there is an identified scalar map coordinate \(b_z(\delta)\), common to all \(t\) at fixed \(z\), such that
\[
L_{t,z}(\delta)\ge c|b_z(\delta)-b_z^\star(t)|^2,\qquad
|\partial_t b_z^\star(t)|\ge c ,
\]
where \(b_z^\star(t)\) is the coordinate of the optimal population map.
We assume that \(b_z^\star\) is continuously differentiable.
The derivative bound separates the optimal map coordinates under nearby source laws, and the first inequality converts the resulting error in a common decision coordinate into loss for the induced model.

\emph{L2. Variation of the source law.}
For each shared component \(j\in\{\Gamma,\theta_{\mathrm G}\}\), let \(\Phi_j(x)\) be a real local coordinate of the corresponding patch or barycenter.
Assume that \(\Phi_j\) is Lipschitz in the component distance in a fixed reference chart, differentiable in \(x\), and has positive influence variance,
\begin{equation}
\zeta_j(s)=-D\Phi_j(x^\star)J^{-1}U(s,x^\star),\qquad
\mathbb E\zeta_j(s)^2\ge c .
\label{eq:source_richness}
\end{equation}
By A1 the reference and population ARC distances are uniformly equivalent, as are the corresponding Hausdorff distances.
At such a source law \(P_s\), assume that the class admits the centered perturbations \(dP_{s,t}=(1+t b(s))\,dP_s\) for small \(|t|\) and \(\|b\|_\infty\le1\), with the conditional data laws fixed.
The proof uses the direction proportional to \(\zeta_j\).
We assume uniform bounds on \(U\) and the coordinate derivatives and uniform continuity of the derivatives along these paths.

\paragraph{Lower bound for adaptation.}
We bound the risk at site \(k\) by giving the estimator its subpopulation membership, \(z\), and the population law.
This additional information can only reduce its optimal risk.
The other sites are independent of site \(k\) and have the same joint law at \(t\) and \(t+h\).
Take \(h=c_0/\sqrt{N_k}\) and a fixed subinterval \(J_1\) in the interior of \(J_0\), so that \(t,t+h\in J_0\) for \(t\in J_1\) and large \(\min_k N_k\).
Choose \(c_0\) small enough that the divergence in Equation~\eqref{eq:gate_kl} is at most \(1/8\).
Pinsker's inequality bounds total variation by \(1/4\), so the sum of the two testing error probabilities is at least \(3/4\).

We select the hypothesis whose optimal coordinate is closer to \(b_z(\widehat\delta_k)\).
On a testing error, the mean value theorem implies that the estimated coordinate differs from the true optimum by at least \(ch/2\).
Thus for \(r_k(t,z)=\mathbb E_{t,z}L_{t,z}(\widehat\delta_k)\), where the expectation includes the other sites,
\[
r_k(t,z)+r_k(t+h,z)\ge c h^2 .
\]
Integration over \(J_1\) bounds \(2\int_{J_0} r_k(t,z)\,dt\) below by \(c|J_1|h^2\).
The density bound and the subpopulation probability bound yield an unconditional risk of at least \(c/N_k\) after integration over \(z\).
Since this bound holds simultaneously for all sites under the same population law, we obtain
\begin{equation}
\mathfrak R_\delta\ge c\sum_k w_k/N_k=cK/N .
\label{eq:supp_lower_feature}
\end{equation}

\paragraph{Lower bounds for the patch and barycenter.}
Fix a component \(j\) and take \(b=\zeta_j/\|\zeta_j\|_\infty\), which is centered by the population equations.
Write \(x_t\) for the local solution under \(P_{s,t}\).
Differentiating \(\mathbb E_{\rm src}\{(1+t b)U(s,x_t)\}=0\) at zero gives
\[
x'_0=-J^{-1}\mathbb E_{\rm src}(b U),\qquad
\left.\frac{d}{dt}\Phi_j(x_t)\right|_{t=0}
=\mathbb E_{\rm src}(b\zeta_j)\ge c .
\]
Hence \(\Phi_j(x_{c_1/\sqrt K})\) and \(\Phi_j(x_{-c_1/\sqrt K})\) differ by at least \(c/\sqrt K\) for fixed small \(c_1>0\).
By the Lipschitz property the two true components have at least this order of separation in the reference distance.

With all \(K\) source inputs observed, the divergence between the two joint laws satisfies
\[
K\,{\rm KL}(P_{s,t},P_{s,-t})
\le K\mathbb E_{\rm src}\frac{4t^2 b^2}{1-t b}
\le 8Kt^2,\qquad t=c_1/\sqrt K .
\]
The conditional data laws coincide, and the first inequality follows from \(\log u\le u-1\).
Choose \(c_1\) small enough to bound total variation by \(1/4\).
The same bound holds after marginalizing over the source inputs.
If the test based on the nearer component errs, the estimation error in the reference distance is at least half the separation.
Uniform equivalence of the metrics and the testing inequality therefore give
\begin{equation}
\mathfrak R_\Gamma\ge c/K,\qquad
\mathfrak R_{\theta_{\mathrm G}}\ge c/K.
\label{eq:supp_lower_structure}
\end{equation}
Both bounds hold for arbitrarily large local samples.
The total minimax risk \(\mathfrak R\) is at least the largest component risk and hence at least one third of their sum.
For comparable source sizes, \(K_{\rm eff}\asymp K\) and \(N^{-1}\le K/N\), which gives Equation~\eqref{eq:lower_total}.
\(\square\)

\subsubsection{Proof of Theorem~\ref{thm:upper}}

On the event in Lemma~S2, squaring Equation~\eqref{eq:supp_root_bound} and applying Lemma~S1 gives
\begin{equation}
\mathbb E\{\|\widehat x-x^\star\|^2\mathbf 1_{\rm loc}\}
\le C\{K_{\rm eff}^{-1}+N^{-1}+(K/N)^2+\eta^2\}.
\label{eq:supp_joint_component_rate}
\end{equation}
Here \(\mathbf 1_{\rm loc}\) indicates the intersection of \(\mathcal A\) in A5 and the event on which the bounds in Lemma~S2 hold.
Lipschitz continuity of \(G\) and \(g\) bounds the sum of the patch and barycenter losses on this event by \(C\|\widehat x-x^\star\|^2\).
On its complement, the bounded loss times the probability in A5 and Lemma~S2 is at most \(C b_{N,K}\).
Thus \(\mathbb E(R_\Gamma+R_{\theta_{\mathrm G}})\le C b_{N,K}\).
Taking expectations in Equation~\eqref{eq:supp_delta_component} on the same event and using \(\sum_k w_k\mathbb E\|e_k\|^2\le CK/N\) establishes the map bound.
Since \((K/N)^2\le K/N\), summing these uniform bounds gives the expected total risk bound, and Markov's inequality gives the rate in probability.
For \(\eta^2=O(a_{N,K})\) and the class in Theorem~\ref{thm:lower}, the upper and lower bounds for total risk match.

For Equation~\eqref{eq:misspecified_rate}, apply \(d^2(x,z)\le2d^2(x,y)+2d^2(y,z)\) with the population solution as the intermediate configuration in each term, using \(d_H\) for the patches.
\(\square\)

\subsubsection{Proof of Theorem~\ref{thm:normal}}

\paragraph{Influence functions.}
Write \(H(x)=h\{g(u,m,v)\}\), \(D=DH(x^\star)\), and \(B_h=-DJ^{-1}\).
The shared-coordinate error in Equation~\eqref{eq:supp_joint_component_rate} is \(O_p(s_{\rm eff}+N^{-1/2}+l+\eta)\).
Applying the expansion in Lemma~S1 to each entry of \(D_xU\) under A3 gives
\[
D_x\widehat U(x^\star)-J=O_p(s_{\rm eff}+N^{-1/2}+l).
\]
Taylor's formula for \(\widehat U\) on the ball in Lemma~S2 yields
\[
J(\widehat x-x^\star)=-\widehat U(x^\star)+\widehat U(\widehat x)
 +O_p\{(s_{\rm eff}+N^{-1/2}+l+\eta)^2\}.
\]
Using A5, multiplying by \(DJ^{-1}\), and expanding \(H\), we obtain
\begin{equation}
H(\widehat x)-H(x^\star)
=\sum_k w_k B_h V_k+\sum_k w_k B_h U_k+
O_p(l+s_{\rm eff}^2+\eta).
\label{eq:supp_two_scale_influence}
\end{equation}
Here \(W=O_p(l)\) by Lemma~S1 and \(N^{-1}\le l\).
Since \(w_k/N_k=1/N\), cluster \(i\) in source \(k\) contributes \(B_hD_sU(s_k,x^\star)[e_{ki}]\) with weight \(1/N\).
Source \(k\) contributes \(B_h U_k\) with weight \(w_k\).
Both contributions account for estimation of the feature maps and the common metric.

\paragraph{Joint limit.}
Let
\[
Z_N=\sqrt N\sum_k w_k B_h V_k,\qquad
Z_K=\sqrt{K_{\rm eff}}\sum_k w_k B_h U_k .
\]
Denote their limiting covariances by \(\Omega_N,\Omega_K\).
Since \(U_k\) is a function of \(s_k\) and \(\mathbb E(V_k\mid s_k)=0\), the cross covariance is zero for every sample size.
The stacked array has independent source blocks.
For its first component the sum of the fourth moments of the blocks is bounded by
\[
C N^2\sum_k w_k^4/N_k^2=C\sum_k w_k^2\longrightarrow0 .
\]
For the second component the bound is \(C K_{\rm eff}^2\sum_k w_k^4\le C K_{\rm eff}\max_k w_k^2\to0\).
Every fixed linear combination thus satisfies the Lindeberg condition, and the multivariate central limit theorem gives Equation~\eqref{eq:two_scale_clt} under A6.
After multiplication of Equation~\eqref{eq:supp_two_scale_influence} by \(\sqrt{K_{\rm eff}}\), the remainder is \(o_p(1)\) by A6 and the local estimation term is \(o_p(1)\) since \(K_{\rm eff}/N\to0\).
The limiting covariance is therefore \(\Omega_K\).
\(\square\)

\paragraph{Variance estimation.}
For a nondegenerate contrast, a consistent estimate of the leading covariance is
\begin{equation}
\begin{aligned}
\widehat B_h&=-DH(\widehat x)\{D_x\widehat U(\widehat x)\}^{-1},\qquad
\widehat\psi_k=\widehat B_h\{U(\widehat s_k,\widehat x)-\widehat U(\widehat x)\},\\
\widehat\Omega_K&=K_{\rm eff}\sum_k w_k^2\widehat\psi_k\widehat\psi_k^\top .
\end{aligned}
\label{eq:supp_source_variance}
\end{equation}
Indeed \(\widehat B_h-B_h=o_p(1)\), and
\(K_{\rm eff}\sum_k w_k^2\mathbb E\|e_k\|^2\le C K_{\rm eff}/N\).
The weighted squared difference between estimated and population influences thus tends to zero in probability.
For the population influences the variance of each weighted second moment is bounded by \(C K_{\rm eff}^2\sum_k w_k^4=o(1)\).
Cauchy--Schwarz then gives \(\widehat\Omega_K\to_p\Omega_K\), so for a scalar contrast the leading variance estimate is \(\widehat\Omega_K/K_{\rm eff}\).

For equal sizes and exact roots on the same smooth branch, the source jackknife in Equation~\eqref{eq:supp_source_jackknife} has the same first-order variance.
At \(\widehat x\) the score with source \(k\) removed equals \(-U(\widehat s_k,\widehat x)/(K-1)\).
Uniform boundedness and invertibility give deletion displacements of order \(1/K\).
Expanding about the full root yields
\[
H(\widehat x_{(-k)})-H(\widehat x)
=-\widehat\psi_k/(K-1)+O_p(K^{-2})
\]
uniformly in \(k\), since deleting one source changes the derivative by \(O(1/K)\).
Substituting this expansion into the jackknife formula establishes first-order equivalence.
The same argument applies to approximate fits when the deletion errors relative to the corresponding exact fits are uniformly \(o_p(1/K)\).
For the eight-source inference study, Equation~\eqref{eq:supp_source_jackknife} uses the \(t_7\) quantile.

\subsubsection{Proof of Theorem~\ref{thm:curv_shift}}

\paragraph{ARC distance in the anchor coordinates.}
Let \(\log_o\) be the inverse of \(\operatorname{Exp}_o\) on the normal ball in A7.
For points \(p_1,p_2\) within radius \(R<r_c\) of \(o\), we first establish the inequality
\begin{equation}
\|\log_o p_1-\log_o p_2\|^2\le C_\kappa(R)d^2(p_1,p_2).
\label{eq:supp_log_comparison}
\end{equation}
Let \(c(t)\) be a unit-speed radial geodesic and \(Y\) a perpendicular Jacobi field with \(Y(0)=0\) and \(Y'(0)\ne0\).
Primes on vector fields denote covariant derivatives.
In the normal ball there are no conjugate points along \(c\).
For \(j(t)=\|Y(t)\|\), the Jacobi equation and the upper sectional curvature bound give
\[
j''(t)=\{\|Y'(t)\|^2-j'(t)^2-
\langle\mathcal R(Y,c')c',Y\rangle\}/j(t)\ge-\kappa j(t),
\]
where \(\mathcal R\) is the curvature tensor with the displayed Jacobi sign convention.
Set \(s_\kappa(t)=\sin(\sqrt\kappa t)/\sqrt\kappa\) for \(\kappa>0\) and \(s_0(t)=t\).
Then \((j's_\kappa-js_\kappa')'\ge0\) and the expression in parentheses vanishes at zero.
Thus \(j/s_\kappa\) is nondecreasing, with limit \(\|Y'(0)\|\) at zero.

For an input direction \(w\) orthogonal to \(c'(0)\), the derivative of \(\operatorname{Exp}_o\) at \(t c'(0)\) applied to \(w\) is \(Y(t)\) with \(Y'(0)=w/t\).
Its norm is at least \(s_\kappa(t)\|w\|/t\).
The radial derivative has unit norm and is orthogonal to these images by the Gauss lemma.
Consequently \(\|D\log_o|_{c(t)}\|\le t/s_\kappa(t)\).
Moreover \(j'/j\ge s_\kappa'/s_\kappa>0\) for \(t\le r_c\).
The radial Hessian identity \(\operatorname{Hess}d(o,\cdot)[Y,Y]=\langle Y',Y\rangle\) follows by differentiating the radial unit vector along a geodesic variation.
It gives convexity of squared distance to \(o\) in this ball, including at the center by continuity.
The minimizing geodesic joining \(p_1,p_2\) therefore stays within radius \(R\).
Integrating \(D\log_o\) along it and using monotonicity of \(t/s_\kappa(t)\) proves Equation~\eqref{eq:supp_log_comparison}.

\paragraph{Excess risk in the target domain.}
Let \(v_0=\log_o\theta_0^\star\), \(v_{\rm G}=\log_o\theta_{\mathrm G}^\star\), and \(w=v_{\rm G}-v_0\).
Since \(\nabla f(v_0)=0\), Taylor's formula in the tangent ball gives
\begin{equation}
f(v_{\rm G})-f(v_0)
=\int_0^1(1-t)w^\top\nabla^2 f(v_0+tw)w\,dt
\le B\|w\|^2/2 .
\label{eq:supp_target_taylor}
\end{equation}
Combining this inequality with Equation~\eqref{eq:supp_log_comparison} proves Theorem~\ref{thm:curv_shift}.
Expanding the sine at zero gives the leading curvature correction.

For the fitted barycenter, split the coordinate difference at \(v_{\rm G}\).
By \(\|x+y\|^2\le2\|x\|^2+2\|y\|^2\) and the same two inequalities,
\[
L_0(\widehat\theta_{\mathrm G})-L_0(\theta_0^\star)
\le B C_\kappa(R)\Delta^2+
B C_\kappa(r_c)d^2(\widehat\theta_{\mathrm G},\theta_{\mathrm G}^\star).
\]
The fitted barycenter lies in the normal ball with probability tending to one.
Since \(C_\kappa(r_c)\le\pi^2/4\), Theorem~\ref{thm:upper} gives Equation~\eqref{eq:overall_generalization}.
The factor \(C_\kappa(R)\) converts the smoothness bound in the anchor coordinates into a bound in ARC distance.
Under an intrinsic risk Hessian bound \(B_{\rm int}\), Taylor expansion along the geodesic from the oracle to the population barycenter gives the bound \(B_{\rm int}\Delta^2/2\).
\(\square\)

\paragraph{Effect of estimating the target map.}
At deployment, we estimate the target feature map by matching information matrices.
Write \(L_0(\theta,a_0)\) for the expected prediction loss at target gate \(a_0\) and parameter \(\theta\).
Let \(M_0(z)\) be the population criterion corresponding to Equation~\eqref{eq:target_deployment}, where \(z=(a_0,v)\) and \(v\) indexes points on the source patch.
Denote its minimizer by \(z^\dagger=(a_0^\dagger,v^\dagger)\) and use the same coordinates for the fitted patch.
Suppose the Hessian of \(M_0\) is bounded below by \(c_0\mathrm{Id}\) on a convex neighborhood containing both interior solutions.
If the uniform score error, including the optimization residual, is \(O_p(t_0)\), strong convexity gives
\[
c_0\|\widehat z-z^\dagger\|\le
\|\nabla M_0(\widehat z)-\nabla M_0(z^\dagger)\|=O_p(t_0).
\]
Let \(t_s\) and \(t_t\) bound the uniform errors in the source and target information fields and their required derivatives, including the error in the feature normalization.
For an exact local solution, uniform positive definiteness and the chain rule give \(t_0=O(t_s+t_t+\sqrt{b_{N,K}})\), where the last term accounts for estimation of the shared patch.
If the risk is locally Lipschitz in the gate, applying Equation~\eqref{eq:overall_generalization} at \(a_0^\dagger\) gives
\[
L_0(\widehat\theta_{\mathrm G},\widehat a_0)
-\min_\theta L_0(\theta,a_0^\dagger)
=O_p\{b_{N,K}+C_\kappa(R)\Delta^2+t_0\},
\]
where the oracle and displacement refer to \(a_0^\dagger\).
Relative to the optimum over both the parameter and the feature map, the excess risk also includes the nonnegative difference
\(\min_\theta L_0(\theta,a_0^\dagger)-\inf_{\theta,a_0}L_0(\theta,a_0)\).
This gap measures the cost of choosing the map by information matching with unlabeled target features.
The term \(t_0\) accounts for estimating that map at deployment.

\subsection{Additional Experimental Details and Results}
\label{sec:supp_exp}

In the simulations of Section~\ref{sec:simulation_studies}, we use 100 replications for each response family in the main comparison, for each Gaussian sensitivity analysis, and for the separate inference experiment.
The additional binomial and Poisson experiments use 20 replications at each of 18 settings per family, for a total of 720 datasets.
Within a replication, all six feasible methods use the same data and rely on the sources for preprocessing, fitting, tuning, and stopping.
An independently drawn target domain supplies features from 1024 clusters for deployment and a separate sample of 1024 clusters for evaluation.

Let \(L_b\) denote the statistic in replication \(b=1,\ldots,R\) and \(s_L\) its sample standard deviation across replications.
We report the mean \(\overline L\) and its Monte Carlo standard error (MCSE),
\[
 \overline L=\frac1R\sum_{b=1}^R L_b,\qquad
 \operatorname{MCSE}(\overline L)=\frac{s_L}{\sqrt R}.
\]
Pointwise 95\% Monte Carlo intervals are \(\overline L\pm t_{0.975,R-1}s_L/\sqrt R\), where \(t_{0.975,R-1}\) is the 97.5th percentile of Student's \(t\) distribution with \(R-1\) degrees of freedom.
For paired comparisons, \(L_b\) is the difference between methods in replication \(b\).
Simulation seeds are \(20261023+100003(b-1)\), with independent offsets for target and diagnostic samples.
The inference experiment uses master seed \(70261023\).

\subsubsection{Simulation Design}
\label{sec:supp_simulation_design}

\paragraph{Random source domains and clustered responses.}
The main setting has $K=8$ sources, $n_k=256$ independent clusters per source, and $m=8$ observations per cluster.
We use $p=8$ fixed-effect coordinates and a single random intercept, so $q=1$.
The generating structure has dimension $r=2$.
Each draw from the source population determines a model parameter, a feature distribution, and an observed coordinate system.
For cluster \(i\) in source \(k\), write \(x_{ki}\) for the observed fixed-effect features, \(\delta_k^{\rm gen}\) for the generating map, and \(\beta_k\) for the fixed effects.
With \(z_{kij}=1\), the linear predictor \(\eta_{ki}\) includes a random intercept \(b_{ki}\) of variance \(v_k\),
\begin{equation}
 \eta_{ki}=\delta_k^{\rm gen}(x_{ki})^\top\beta_k+b_{ki},
 \qquad b_{ki}\sim \mathcal N(0,v_k),
 \label{eq:supp_response_design}
\end{equation}
where \(\mathcal N\) denotes a normal distribution parameterized by its mean and variance, and \(x_{kij}=x_{ki}\) for all observations in cluster \(i\).
Conditional on the features and \(b_{ki}\), the \(m\) labels are independent draws from \(\mathcal N(\eta_{ki},0.75)\), a Bernoulli distribution with success probability \(\operatorname{logit}^{-1}(\eta_{ki})\), or a Poisson distribution with mean \(\exp(\eta_{ki})\).
The binomial design thus uses one trial per measurement occasion.

We generate source parameters on a two-dimensional hyperbolic reference structure centered at the fixed-effect vector
\[
 \beta_{\rm c}=(0.45,0.32,0.25,0.12,-0.08,-0.18,-0.24,1.00)^\top
\]
and variance coordinate \(\nu_{\rm c}=0.5+0.75/m\).
The subscript \({\rm c}\) marks the center of the reference structure.
The source dispersion parameter \(\tau\) controls the range of two independent tangent coordinates \(\xi_{k1}\) and \(\xi_{k2}\),
\[
 \xi_{k\ell}\sim\operatorname{Unif}(-0.9\tau,0.9\tau),\qquad \ell=1,2,
\]
which specify a tangent vector in two fixed orthonormal directions.
Applying the reference exponential map at the center gives \(\beta_k\) and the variance coordinate \(\nu_k\), with \(v_k=\nu_k-0.75/m>0\).
We hold the directions fixed across replications.
Using seed 8021, we generate and orthonormalize an $8\times2$ standard-normal matrix, append the variance-direction entries $(0.1,-0.15)$, and orthonormalize the resulting directions in hyperbolic tangent coordinates.
The reference metric for the fixed effects is \(\operatorname{diag}(1,\ldots,1,C_0)\), where \(C_0\) is the second moment of the last adapted feature in Equation~\eqref{eq:supp_generating_gate}.
The target is an independent draw from the same mechanism.
We use the same reference structure for all three response families.
Any discrepancy between this structure and a geodesic patch under the fitted metric contributes to \(b_{\mathrm{str}}^2\) in Equation~\eqref{eq:misspecified_rate}.

\paragraph{Observed features and nonlinear adaptation.}
Let \(u_{ki}\in\mathbb R^8\) be the latent feature vector for cluster \(i\) in source \(k\), with independent coordinates conditional on a source parameter \(s_k\sim\operatorname{Unif}(0.45,0.60)\).
The first seven coordinates are uniform on \([-\sqrt3,\sqrt3]\), and the eighth is uniform on
\[
 \mathcal S(s_k)=\{-\sqrt{2-s_k^2},-s_k,s_k,\sqrt{2-s_k^2}\}.
\]
Let \(c\) denote the number of feature names shared by the sources.
The observed vector is \(x_{ki}=M_ku_{ki}\), where \(M_k=\operatorname{diag}(\mathrm{Id}_c,L_k,d_{k8})\) is the source transformation and \(\mathrm{Id}_c\) is the \(c\times c\) identity matrix.
The lower triangular block \(L_k\) has dimension \((7-c)\times(7-c)\), independent \(\operatorname{Unif}(0.7,1.3)\) diagonal entries, and \(\mathcal N(0,0.09^2)\) entries below the diagonal.
For \(c=7\) this block is empty.
The final scale \(d_{k8}\) is uniform on \([0.7,1.3]\).
For each pair of sources, the nominal feature overlap \(\alpha=c/(16-c)\) is the size of the intersection of the two sets of feature names divided by the size of their union.

Let \(h_0(t)=4\{\tanh(1.1t)-t\tanh(1.1)\}\) be the scalar basis function and \(e_8\) the eighth standard basis vector in \(\mathbb R^8\).
The generating map is \(\delta_k^{\rm gen}(x_{ki})=u_{ki}+a_k^{\rm gen}h_0(u_{ki,8})e_8\), where \(u_{ki,8}\) is the last latent feature and the gate \(a_k^{\rm gen}\) solves the following equation on \([0,1.4]\).
\begin{equation}
 \frac14\sum_{t\in\mathcal S(s_k)}\{t+a_k^{\rm gen}h_0(t)\}^2=C_0,
 \qquad
 C_0=\frac14\sum_{t\in\mathcal S(0.55)}\{t+0.4h_0(t)\}^2.
 \label{eq:supp_generating_gate}
\end{equation}
This choice fixes the second moment of the last adapted feature across domains, while its distribution and observed representation may vary.
We fit the source models to the observed features and labels and use the generating matrices, gates, and latent coordinates only to assess estimation error.

\begin{table}[t]

\centering\renewcommand{\baselinestretch}{1}\small
\renewcommand{\arraystretch}{1.1}
\caption{Simulation settings.
The main comparison and Gaussian sensitivity studies use 100 replications.
The binomial and Poisson extensions each use 20 replications at all 18 settings.
Each grid varies the indicated quantities and holds the others at their main values.}
\label{tab:simulation_design}
\begin{tabular}{@{}>{\raggedright\arraybackslash}p{0.25\textwidth}>{\raggedright\arraybackslash}p{0.29\textwidth}>{\raggedright\arraybackslash}p{0.38\textwidth}@{}}
\toprule
Quantity & Main setting & Sensitivity values or role\\
\midrule
Response family & Gaussian, binomial, Poisson & Three-family main comparison, binomial and Poisson extensions\\
Dimensions & $p=8$, $q=1$, $r=2$ & Fixed throughout these extensions\\
Sources and clusters & $K=8$, $n_k=256$ & $n_k\in\{128,256,512,1024\}$ at $K=8$\\
Cluster size & $m=8$ & $m\in\{4,8,12\}$\\
Shared coordinates & $c=3$ & $c\in\{3,5,6,7\}$, $\alpha\in\{3/13,5/11,3/5,7/9\}$\\
Source dispersion & $\tau=0.5$ & $\tau\in\{0,0.25,0.50,0.75\}$\\
Source-count design I & $n_k=256$ & $K\in\{4,8,16,32\}$\\
Source-count design II & $\sum_k n_k=2048$ & Same $K$ grid, $n_k\in\{512,256,128,64\}$, respectively\\
Target samples & Features from 1024 clusters & 1024 additional test clusters\\
Source diagnostic sample & 512 feature vectors & Independent sample from each fitted source domain\\
\bottomrule
\end{tabular}
\end{table}

\subsubsection{Comparison Methods and Numerical Implementation}
\label{sec:supp_comparison_methods}

\paragraph{HFDG-GLMMs and its ablations.}
We use Equation~\eqref{eq:structured_adapter} with \(d_k=1\) and \(A_k(x)=\widehat L_{X,k}^{-1}x\).
Here \(\widehat L_{X,k}\) denotes the \(8\times8\) lower triangular Cholesky factor of the sample covariance of \(x_{ki}\) computed with divisor \(n_k\).
Writing \(a_k\) for the single gate coefficient and \(\widetilde x=A_k(x)\), we use \(h_{k1}(\widetilde x)=h_0(\widetilde x_8)e_8\) to adapt the eighth coordinate,
\begin{equation}
 \delta_k(x)=\widetilde x+a_kh_0(\widetilde x_8)e_8,\qquad -0.7\leq a_k\leq0.7.
 \label{eq:supp_fitted_adapter}
\end{equation}
The linear term in \(h_0\) anchors the nonlinear transformation.
We initialize the gates at zero and estimate them with penalty \(0.01K^{-1}\sum_k a_k^2\).

For each candidate gate, we profile the marginal GLMM likelihood and differentiate the outer criterion with respect to the gate, accounting for changes in both the local estimate and the information matrix.
For binomial and Poisson responses, we use a local two-dimensional graph and evaluate the pooled observed information at each fitted source parameter.
Let \(H_k\) be the pooled matrix evaluated at \(\widehat\theta_k\), \(\lambda_{\min}(H_k)\) its smallest eigenvalue, and \(h_N\) the lower bound on that eigenvalue.
With \(\mathrm{Id}\) the identity matrix of the same size as \(H_k\) and \(s_+=\max(s,0)\), the adjusted metric is
\[
 \widetilde I_k=H_k+\{h_N-\lambda_{\min}(H_k)\}_+\mathrm{Id},
 \qquad h_N=0.25/\sqrt{\sum_k n_k}.
\]
We use \(\widetilde I_k\) to approximate squared ARC distances in the graph projection and restricted barycenter calculations.
For Gaussian responses, we use the hyperbolic geometry of the cluster-mean model.

The distribution-alignment ablation learns source maps $f_k(x)=x+B_k\tanh(Wx)$ directly from observed coordinates.
The common, fixed matrix $W\in\mathbb R^{16\times8}$ has entries generated as $\mathcal N(0,0.55^2)$ with seed 881.
We estimate \(B_k\in\mathbb R^{8\times16}\) with each entry constrained to \([-0.7,0.7]\).
For the transformed features, let \(\widehat\mu_k\), \(\widehat v_{k\ell}\), and \(\widehat C_k\) denote the sample mean vector, variance of coordinate \(\ell\), and covariance matrix, respectively.
The alignment criterion sums discrepancies over distinct source pairs \(k<k'\) and penalizes small eigenvalues,
\begin{align}
 &\sum_{k<k'}\left[
   \|\widehat\mu_k-\widehat\mu_{k'}\|_2^2
   +\sum_{\ell=1}^{8}(\widehat v_{k\ell}-\widehat v_{k'\ell})^2
   \right]
 +10\sum_{k=1}^K\sum_{\ell=1}^{8}
   \{\gamma_k-\lambda_\ell(\widehat C_k)\}_+^2,
 \label{eq:supp_coral_objective}\\[-4pt]
 &\hspace{35mm}
 \gamma_k=\tfrac12\lambda_{\min}(\widehat{\operatorname{Cov}}(X^k)).\nonumber
\end{align}
Here \(\lambda_\ell(\widehat C_k)\) denotes the \(\ell\)th eigenvalue of the transformed feature covariance matrix.
The threshold \(\gamma_k\) is half the smallest eigenvalue of the sample covariance \(\widehat{\operatorname{Cov}}(X^k)\) of the original features.
We start from zero output weights and two normal perturbations with standard deviation 0.02, retaining the fit with the smallest criterion.
The resulting local GLMMs use the same patch estimation and restricted aggregation as HFDG-GLMMs.

Direct pooling retains the maps and GLMMs fitted by HFDG-GLMMs and averages the fitted parameters in common coordinates.
The resulting estimate is
\begin{equation}
 \widehat\theta_{\rm NG}=\frac1K\sum_{k=1}^K
       \widehat\theta_k(\widehat\delta_k).
 \label{eq:supp_direct_pooling}
\end{equation}
In the simulations, we express the fitted parameters in coordinates \((\beta_k,\log v_k)\) for binomial and Poisson responses and \((\beta_k,\log\nu_k)\) for Gaussian cluster means.
Here \(v_k\) is the random-intercept variance and \(\nu_k=v_k+0.75/m\) is the variance of the Gaussian cluster mean given the features.
Thus direct pooling takes arithmetic means of the coefficients and geometric means of the variances on their original scale.
Since the sources are equally large, each receives weight \(1/K\).
Both procedures use the same fitted target map, so differences in prediction reflect the aggregation rule.

\paragraph{Other feasible methods.}
FedAvg-GLMM averages the local GLMM parameters fitted to the observed features.
GroupDRO-GLMM minimizes the largest marginal negative log-likelihood per observation across sources, with ridge penalty \(10^{-4}\|\beta\|_2^2/2\) on the fixed effects.
For discrete responses, we initialize the constrained optimization with weights proportional to exponentiated source risks.
For Maximin-GLMM, let \(\pi\in\mathbb R^K\) be a vector of source weights and \(\boldsymbol 1\) the vector of \(K\) ones.
Write \(\widehat\theta_k^{\rm raw}\) for the local estimate using the observed features, \(\widehat B\) for the matrix with their fixed-effect estimates as rows, and \(\widehat C_X\) for the pooled second-moment matrix of these features.
The optimal weights \(\widehat\pi\) and the aggregate \(\widehat\theta_{\rm MM}\) satisfy
\[
 \widehat\pi\in\arg\min_{\pi\geq0,\,\boldsymbol 1^\top\pi=1}
       \pi^\top\widehat B\widehat C_X\widehat B^\top\pi,
 \qquad \widehat\theta_{\rm MM}=\sum_k\widehat\pi_k\widehat\theta_k^{\rm raw}.
\]
The same weights apply to the log variances.
All three methods match features by position.
Best Single Source uses target labels for selection, so the extension tables compare the six feasible methods.

\paragraph{Likelihood integration and numerical checks.}
For discrete responses, we constrain the fixed effects to $[-4,4]$ and the random-intercept variance to $[0.005,1.5]$.
We compare adaptive Gauss--Hermite quadrature with 15 and 31 nodes, using node pairs $(31,61)$ and $(61,101)$ for subsequent checks.
We accept a fit if the discrepancies in the loss and score are at most $10^{-4}$ and $10^{-3}$, respectively, and the projected gradients of the local likelihood are at most $10^{-5}$.
Distribution alignment uses the same projected-gradient tolerance of \(10^{-5}\).
We optimize the gates and graph coordinates by L-BFGS-B, with continuation based on source data alone.
We use nearby generalized gradients at active parameter or eigenvalue constraints.
Both geometric fits met the prespecified stationarity tolerance of \(2\times10^{-4}\) in all 720 datasets and the tighter tolerance of \(10^{-4}\) in 719.
The remaining dataset was Poisson replication 5 with \(K=32\) and \(n_k=64\).
Its stationarity measures were \(1.8623\times10^{-4}\) for HFDG-GLMMs and \(1.6389\times10^{-4}\) for distribution alignment.
All 20 replications at each setting enter the analysis.

\subsubsection{Statistical Inference and Prediction}
\label{sec:supp_inference_prediction}

We evaluate the predictive distribution by the target marginal negative log-likelihood (log score).
For binomial and Poisson responses, Table~\ref{tab:simulation_main} reports the score per cluster over 100 paired replications.
To compare cluster sizes in the additional experiments, we divide each cluster score by \(m\) and report the score per observation.
The rows labeled Main in these tables use a separate set of 20 paired replications.

For test cluster \(i\) with features \(x_{0i}\), let \(\widehat\mu_0\) and \(\mu_0^{\rm gen}\) denote the fitted and generating marginal means.
The prediction mean squared error (MSE) is
\[
 \frac1{1024}\sum_{i=1}^{1024}
   \{\widehat\mu_0(x_{0i})-\mu_0^{\rm gen}(x_{0i})\}^2,
\]
where both means integrate out the random intercept.
The marginal mean equals the fixed-effect predictor for Gaussian responses and the logistic-normal success probability for binomial responses.
For a Poisson model with feature map \(\delta\), coefficients \(\beta\), and random-intercept variance \(v\), it equals \(\exp\{\delta(x)^\top\beta+v/2\}\).
Target likelihood integration is checked with node pairs $(61,101)$, $(101,151)$, and $(151,201)$ at loss tolerance $10^{-4}$.

In the separate inference design, reflection symmetry sets \(\beta_{1,\star}\), the first fixed-effect coefficient of the population barycenter \(\theta_{\mathrm G}^\star\), to zero.
Each replication draws \(K=8\) independent sources.
Let \(\widehat\zeta\) denote the full-sample estimate of this coefficient, \(\widehat\zeta_{(-k)}\) its estimate after omitting source \(k\), and \(\overline\zeta_{(-)}=K^{-1}\sum_k\widehat\zeta_{(-k)}\) the average deletion estimate.
The 95\% jackknife interval is
\begin{equation}
 \widehat\zeta\ \pm\ t_{0.975,K-1}
 \left\{\frac{K-1}{K}\sum_{k=1}^K
   (\widehat\zeta_{(-k)}-\overline\zeta_{(-)})^2\right\}^{1/2}.
 \label{eq:supp_source_jackknife}
\end{equation}
We reestimate the local models, maps, and shared patch after each deletion and recompute the restricted barycenter.
The jackknife thus accounts for joint estimation of these quantities in Theorem~\ref{thm:normal}.
With eight sources, \(t_{0.975,K-1}\) is the 97.5th percentile of Student's \(t\) distribution with seven degrees of freedom.
Table~\ref{tab:supp_inference_complete} gives the estimates plotted in Figure~\ref{fig:statistical_inference}.
We define empirical coverage \(\widehat c\) as the proportion of the 100 intervals containing \(\beta_{1,\star}\) and report its MCSE \(\{\widehat c(1-\widehat c)/100\}^{1/2}\) and a Wilson interval.

\begin{table}[t]
\centering\renewcommand{\baselinestretch}{1}\footnotesize
\renewcommand{\arraystretch}{1.1}
\caption{Inference for the population contrast $\beta_{1,\star}=0$ under the separate symmetric design.
Entries are empirical coverage and mean interval length (MCSEs).
Each family uses 100 replications and $t_7$ jackknife intervals.
DA denotes distribution alignment and NG denotes direct pooling without the geodesic constraint.}
\label{tab:supp_inference_complete}
\resizebox{0.7\textwidth}{!}{%
\begin{tabular}{@{}llrr@{}}
\toprule
Family & Method & Coverage & Interval length \\
\midrule
Gaussian & FedAvg & 0.98 (0.014) & 0.442 (0.008) \\
 & GroupDRO & 0.94 (0.024) & 0.495 (0.027) \\
 & Maximin & 0.90 (0.030) & 0.693 (0.042) \\
 & HFDG (DA) & 0.96 (0.020) & 0.548 (0.016) \\
 & HFDG (NG) & 0.98 (0.014) & 0.458 (0.009) \\
 & HFDG & 0.99 (0.010) & 0.463 (0.009) \\
\addlinespace
Binomial & FedAvg & 0.98 (0.014) & 0.449 (0.009) \\
 & GroupDRO & 0.90 (0.030) & 0.801 (0.048) \\
 & Maximin & 0.91 (0.029) & 0.769 (0.040) \\
 & HFDG (DA) & 0.97 (0.017) & 0.631 (0.020) \\
 & HFDG (NG) & 0.97 (0.017) & 0.464 (0.009) \\
 & HFDG & 0.96 (0.020) & 0.498 (0.012) \\
\addlinespace
Poisson & FedAvg & 0.98 (0.014) & 0.439 (0.009) \\
 & GroupDRO & 0.90 (0.030) & 0.964 (0.058) \\
 & Maximin & 0.88 (0.032) & 0.690 (0.039) \\
 & HFDG (DA) & 0.98 (0.014) & 0.670 (0.020) \\
 & HFDG (NG) & 0.97 (0.017) & 0.454 (0.009) \\
 & HFDG & 0.95 (0.022) & 0.530 (0.015) \\
\bottomrule
\end{tabular}}
\end{table}

\subsubsection{Heterogeneity Experiments and Their Theoretical Interpretation}
\label{sec:supp_heterogeneity}

The balanced designs in Table~\ref{tab:simulation_design} distinguish the effect of sampling more clusters within each domain from that of sampling more domains.
Here \(N=K n_km\) and \(K_{\mathrm{eff}}=K\).
Together with the map complexity radius \(\varepsilon_\delta\), these quantities determine the upper bounds for the patch, adaptation, and barycenter losses \(R_\Gamma\), \(R_\delta\), and \(R_{\theta_{\mathrm G}}\) in Theorem~\ref{thm:upper}.
Tables~\ref{tab:supp_binomial_log}--\ref{tab:supp_poisson_mse} report results for 18 settings per response family.
HFDG-GLMMs achieves the lowest mean prediction MSE in all 36 comparisons and the lowest mean log score in 35.
For Poisson responses at \(\tau=0\), its log score and that of direct pooling agree to the reported precision.

For each source \(k\), \(\widehat{\mathbb E}_k\) averages over 512 independent diagnostic feature vectors \(X\).
Write \(\theta_k^{\rm gen}=(\beta_k,\log v_k)\) for the generating parameter in the two discrete families and \(\widehat\beta_k\) for the fixed-effect component of \(\widehat\theta_k\).
We denote the mean squared errors in the parameter coordinates, feature maps, and fixed-effect predictors by \(D_\theta\), \(D_{\rm map}\), and \(D_\eta\), respectively, where
\[
\begin{aligned}
D_\theta&=K^{-1}\sum_k\|\widehat\theta_k-\theta_k^{\rm gen}\|^2,\\
D_{\rm map}&=K^{-1}\sum_k\widehat{\mathbb E}_k\|\widehat\delta_k(X)-\delta_k^{\rm gen}(X)\|^2,\\
D_\eta&=K^{-1}\sum_k\widehat{\mathbb E}_k
 \{\widehat\delta_k(X)^\top\widehat\beta_k-\delta_k^{\rm gen}(X)^\top\beta_k\}^2.
\end{aligned}
\]
Here \(\|\cdot\|\) is the Euclidean norm, and the superscript \({\rm gen}\) denotes the generating value.
The diagnostics \(D_\theta\) and \(D_\eta\) include local fitting error, and \(D_{\rm map}\) measures discrepancies between the feature maps themselves.
In Theorem~\ref{thm:upper}, \(R_\delta\) measures the effect of the maps on the induced population models.
Similarly, the residual distance to the fitted patch measures fit to the sampled models, while \(d_H^2(\widehat\Gamma,\Gamma^\star)\) measures error in estimating the population patch.

\paragraph{Information within sources.}
As Table~\ref{tab:supp_mechanism} shows, increasing \(n_k\) from 128 to 1024 reduces the squared parameter error \(D_\theta\) from 0.404 to 0.041 for binomial responses and from 0.125 to 0.0276 for Poisson responses.
The corresponding map errors \(D_{\rm map}\) fall from 0.303 to 0.0646 and from 0.283 to 0.0618.
Increasing \(m\), the number of measurements sharing a random intercept, from 4 to 12 also lowers prediction MSE for HFDG-GLMMs in both families.

\paragraph{Feature space heterogeneity.}
At every level of feature overlap, HFDG-GLMMs has lower mean losses than distribution alignment.
For example, with \(c=6\) shared coordinates, their binomial MSEs multiplied by \(10^3\) are 5.337 and 21.25, respectively.
The corresponding Poisson MSEs on the original scale are 2.471 and 11.46.

\paragraph{Source dispersion and target displacement.}
As \(\tau\) increases from 0 to 0.75, both mean log score and prediction MSE rise for HFDG-GLMMs in each family.
Changing \(\tau\) affects both the spread \(\rho\) and the target displacement \(d(\theta_0^\star,\theta_{\mathrm G}^\star)\) in the curvature--radius bound of Theorem~\ref{thm:curv_shift}.

\paragraph{Learning across sources under two sampling budgets.}
With \(n_k=256\) clusters per source, increasing \(K\) from 4 to 32 increases the total sample size and lowers prediction MSE for HFDG-GLMMs in both families.
Holding the total at \(\sum_k n_k=2048\) instead reduces the number of clusters per source from 512 to 64 over the same range of \(K\).
The local parameter error \(D_\theta\) then rises from 0.0811 to 1.920 for binomial responses and from 0.0444 to 0.307 for Poisson responses.
Map errors rise from about 0.095 to about 0.655 in both families.
Despite the loss of local precision, binomial target MSE falls overall, while Poisson target MSE reaches its minimum at \(K=16\).
With a fixed sample size, the design therefore trades precision within each domain for more information about variation across domains.

\begin{table}[t]
\centering\renewcommand{\baselinestretch}{1}\footnotesize
\renewcommand{\arraystretch}{1.1}
\caption{HFDG source diagnostics under increasing cluster count and increasing source count at a fixed total of 2048 clusters.
Entries are means (MCSEs) over 20 replications.
$D_\theta$, $D_{\rm map}$, and $D_\eta$ are coordinate parameter, feature map, and linear-predictor squared errors defined in the text.}
\label{tab:supp_mechanism}
\resizebox{0.9\textwidth}{!}{%
\begin{tabular}{@{}llrrr@{}}
\toprule
Family & Setting & $D_\theta$ & $D_{\rm map}$ & $D_\eta$ \\
\midrule
\addlinespace
\multicolumn{5}{@{}l}{Binomial: $K=8$, varying $n_k$} \\
 & 128 & 0.4043 (0.061) & 0.3031 (0.0061) & 0.1212 (0.0042) \\
 & 256 & 0.1425 (0.0081) & 0.154 (0.0031) & 0.06037 (0.0015) \\
 & 512 & 0.07566 (0.0056) & 0.09384 (0.0012) & 0.04191 (0.0012) \\
 & 1024 & 0.0411 (0.0019) & 0.06463 (0.0011) & 0.03401 (0.00085) \\
\addlinespace
\multicolumn{5}{@{}l}{Binomial: $\sum_k n_k=2048$, varying $K$} \\
 & 4 & 0.08106 (0.0067) & 0.09612 (0.0024) & 0.04354 (0.0023) \\
 & 8 & 0.1425 (0.0081) & 0.154 (0.0031) & 0.06037 (0.0015) \\
 & 16 & 0.3748 (0.032) & 0.2889 (0.0038) & 0.1165 (0.0025) \\
 & 32 & 1.92 (0.15) & 0.6564 (0.01) & 0.248 (0.0046) \\
\addlinespace
\multicolumn{5}{@{}l}{Poisson: $K=8$, varying $n_k$} \\
 & 128 & 0.1253 (0.005) & 0.2831 (0.0055) & 0.07166 (0.0032) \\
 & 256 & 0.0654 (0.003) & 0.1415 (0.0031) & 0.03704 (0.0015) \\
 & 512 & 0.03783 (0.0014) & 0.08647 (0.0012) & 0.02899 (0.00088) \\
 & 1024 & 0.02757 (0.00097) & 0.06178 (0.001) & 0.0273 (0.00074) \\
\addlinespace
\multicolumn{5}{@{}l}{Poisson: $\sum_k n_k=2048$, varying $K$} \\
 & 4 & 0.0444 (0.0022) & 0.09436 (0.0027) & 0.03424 (0.0017) \\
 & 8 & 0.0654 (0.003) & 0.1415 (0.0031) & 0.03704 (0.0015) \\
 & 16 & 0.1118 (0.0041) & 0.2667 (0.0038) & 0.07163 (0.0025) \\
 & 32 & 0.3067 (0.0083) & 0.6547 (0.011) & 0.1452 (0.0025) \\
\bottomrule
\end{tabular}}
\end{table}

\paragraph{Contributions of adaptation and geometric aggregation.}
Across all 36 settings, using the fitted GLMMs to guide adaptation lowers both mean target losses relative to distribution alignment.
Keeping the fitted maps fixed isolates the contribution of restricted aggregation.
Relative to direct pooling, it lowers mean prediction MSE in all 36 settings and mean log score in 35, with a tie for Poisson responses at \(\tau=0\).
At \(\tau=0.75\), the reductions in mean log score per observation are 0.0041 for binomial and 0.008 for Poisson responses.

\begin{table}[t]
\centering\renewcommand{\baselinestretch}{1}\footnotesize
\renewcommand{\arraystretch}{1.1}
\caption{Binomial target log score per observation.
Entries are means (MCSEs) from 20 paired replications.
The Main row gives the reference setting for each grid.
Only the indicated factor varies within a grid.
DA denotes distribution alignment and NG denotes direct pooling without the geodesic constraint.
Boldface marks the smallest mean in each row.}
\label{tab:supp_binomial_log}
\resizebox{\textwidth}{!}{%
\begin{tabular}{@{}lrrrrrr@{}}
\toprule
Setting & FedAvg & GroupDRO & Maximin & HFDG (DA) & HFDG (NG) & HFDG \\
\midrule
Main & 0.585 (0.0039) & 0.5881 (0.0029) & 0.5845 (0.0034) & 0.599 (0.0042) & 0.5833 (0.0044)  & \textbf{0.5816 (0.004)}\\
\addlinespace
\multicolumn{7}{@{}l}{\emph{Clusters per source $n_k$}} \\
128 & 0.5874 (0.0047) & 0.5888 (0.0043) & 0.5914 (0.0038) & 0.627 (0.0091)  & 0.5875 (0.0051) & \textbf{0.5841 (0.0048)}\\
512 & 0.5865 (0.0041) & 0.5875 (0.0033) & 0.5882 (0.0033) & 0.6071 (0.0066)  & 0.5849 (0.0046) & \textbf{0.5833 (0.0042)}\\
1024 & 0.5845 (0.0038) & 0.5877 (0.0024) & 0.5878 (0.0028) & 0.605 (0.0058)  & 0.583 (0.0042)& \textbf{0.5823 (0.0039)} \\
\addlinespace
\multicolumn{7}{@{}l}{\emph{Observations per cluster $m$}} \\
4 & 0.5924 (0.0043) & 0.5944 (0.0031) & 0.5953 (0.0045) & 0.6077 (0.0047)  & 0.5901 (0.0049) & \textbf{0.5885 (0.0045)}\\
12 & 0.5796 (0.0034) & 0.5837 (0.0027) & 0.5805 (0.0033) & 0.5911 (0.0038)  & 0.5784 (0.0041) & \textbf{0.577 (0.0035)}\\
\addlinespace
\multicolumn{7}{@{}l}{\emph{Shared coordinates $c$}} \\
5 & 0.5841 (0.004) & 0.5871 (0.003) & 0.5869 (0.003) & 0.6002 (0.0055)  & 0.5833 (0.0044) & \textbf{0.5822 (0.0038)}\\
6 & 0.5803 (0.0035) & 0.585 (0.003) & 0.5856 (0.0033) & 0.6106 (0.0068)  & 0.5808 (0.0039) & \textbf{0.5793 (0.0037)}\\
7 & 0.5846 (0.0037) & 0.5866 (0.0033) & 0.5846 (0.003) & 0.6086 (0.0061)  & 0.5846 (0.0044) & \textbf{0.582 (0.0039)}\\
\addlinespace
\multicolumn{7}{@{}l}{\emph{Source dispersion $\tau$}} \\
0 & 0.5809 (0.0015) & 0.5829 (0.0017) & 0.5822 (0.0014) & 0.595 (0.0028)  & 0.5788 (0.0015) & \textbf{0.5787 (0.0015)}\\
0.25 & 0.5827 (0.0025) & 0.5846 (0.0021) & 0.583 (0.0026) & 0.5958 (0.0031)  & 0.5805 (0.0027) & \textbf{0.58 (0.0026)}\\
0.75 & 0.5903 (0.0055) & 0.5907 (0.0032) & 0.5882 (0.0042) & 0.6059 (0.0058)  & 0.59 (0.0069) & \textbf{0.5859 (0.0056)}\\
\addlinespace
\multicolumn{7}{@{}l}{\emph{Sources $K$, fixed $n_k=256$}} \\
4 & 0.5862 (0.0039) & 0.5881 (0.0023) & 0.5878 (0.003) & 0.6023 (0.0041)  & 0.583 (0.0039) & \textbf{0.5824 (0.0037)}\\
16 & 0.5837 (0.0038) & 0.5876 (0.0029) & 0.5873 (0.0029) & 0.6027 (0.0046)  & 0.5826 (0.0043) & \textbf{0.5807 (0.004)}\\
32 & 0.5831 (0.0038) & 0.5878 (0.0022) & 0.5885 (0.0023) & 0.602 (0.0054)  & 0.5827 (0.0044) & \textbf{0.5806 (0.004)}\\
\addlinespace
\multicolumn{7}{@{}l}{\emph{Sources $K$, fixed $\sum_k n_k=2048$}} \\
4 & 0.5863 (0.0038) & 0.5879 (0.0035) & 0.5884 (0.0037) & 0.6082 (0.0046)  & 0.5833 (0.0039) & \textbf{0.5832 (0.0039)}\\
16 & 0.5851 (0.0044) & 0.589 (0.0033) & 0.5914 (0.003) & 0.6199 (0.0087)  & 0.5855 (0.005) & \textbf{0.5825 (0.0047)}\\
32 & 0.5879 (0.0039) & 0.5901 (0.0034) & 0.5945 (0.0033) & 0.6279 (0.0094) & 0.5878 (0.004) & \textbf{0.583 (0.0039)} \\
\bottomrule
\end{tabular}}
\end{table}

\begin{table}[t]
\centering\renewcommand{\baselinestretch}{1}\footnotesize
\renewcommand{\arraystretch}{1.1}
\caption{Poisson target log score per observation.
Entries are means (MCSEs) from 20 paired replications.
The Main row gives the reference setting for each grid.
Only the indicated factor varies within a grid.
DA denotes distribution alignment and NG denotes direct pooling without the geodesic constraint.
Boldface marks the smallest mean in each row.}
\label{tab:supp_poisson_log}
\resizebox{\textwidth}{!}{%
\begin{tabular}{@{}lrrrrrr@{}}
\toprule
Setting & FedAvg & GroupDRO & Maximin & HFDG (DA) & HFDG (NG) & HFDG \\
\midrule
Main & 1.483 (0.0056) & 1.48 (0.0049) & 1.484 (0.0059) & 1.53 (0.01) & 1.484 (0.0064) & \textbf{1.477 (0.0051)} \\
\addlinespace
\multicolumn{7}{@{}l}{\emph{Clusters per source $n_k$}} \\
128 & 1.485 (0.0055) & 1.49 (0.0073) & 1.492 (0.0064) & 1.597 (0.02)  & 1.491 (0.0068) & \textbf{1.479 (0.0054)}\\
512 & 1.487 (0.0071) & 1.487 (0.0064) & 1.489 (0.0069) & 1.541 (0.013)  & 1.489 (0.0077) & \textbf{1.481 (0.0061)}\\
1024 & 1.483 (0.0061) & 1.486 (0.0067) & 1.488 (0.0064) & 1.542 (0.016)  & 1.484 (0.0069) & \textbf{1.479 (0.0059)}\\
\addlinespace
\multicolumn{7}{@{}l}{\emph{Observations per cluster $m$}} \\
4 & 1.546 (0.0084) & 1.543 (0.0058) & 1.55 (0.0085) & 1.643 (0.019)  & 1.552 (0.013) & \textbf{1.536 (0.0073)}\\
12 & 1.453 (0.005) & 1.453 (0.0042) & 1.453 (0.0053) & 1.484 (0.0083)  & 1.453 (0.0054) & \textbf{1.448 (0.0047)}\\
\addlinespace
\multicolumn{7}{@{}l}{\emph{Shared coordinates $c$}} \\
5 & 1.483 (0.0056) & 1.486 (0.0055) & 1.487 (0.0065) & 1.532 (0.011)  & 1.484 (0.0067) & \textbf{1.479 (0.0058)}\\
6 & 1.476 (0.0046) & 1.485 (0.0055) & 1.482 (0.0056) & 1.556 (0.015)  & 1.477 (0.0051) & \textbf{1.473 (0.0046)}\\
7 & 1.484 (0.0058) & 1.488 (0.0076) & 1.485 (0.0056) & 1.551 (0.014) & 1.487 (0.0065) & \textbf{1.478 (0.0054)} \\
\addlinespace
\multicolumn{7}{@{}l}{\emph{Source dispersion $\tau$}} \\
0 & 1.465 (0.0052) & 1.471 (0.0052) & 1.467 (0.0045) & 1.492 (0.0076)  & 1.461 (0.0049) & \textbf{1.461 (0.0049)}\\
0.25 & 1.472 (0.0043) & 1.474 (0.0046) & 1.472 (0.0045) & 1.497 (0.0072)  & 1.467 (0.0042) & \textbf{1.466 (0.0041)}\\
0.75 & 1.503 (0.008) & 1.524 (0.016) & 1.499 (0.0086) & 1.586 (0.017) & 1.496 (0.0071)  & \textbf{1.488 (0.0049)}\\
\addlinespace
\multicolumn{7}{@{}l}{\emph{Sources $K$, fixed $n_k=256$}} \\
4 & 1.486 (0.0063) & 1.49 (0.0072) & 1.489 (0.007) & 1.524 (0.01) & 1.485 (0.0062) & \textbf{1.478 (0.0052)} \\
16 & 1.482 (0.0053) & 1.483 (0.0062) & 1.486 (0.0061) & 1.54 (0.011)  & 1.483 (0.0058) & \textbf{1.476 (0.005)}\\
32 & 1.481 (0.0057) & 1.486 (0.0084) & 1.489 (0.0064) & 1.536 (0.012)  & 1.484 (0.0067) & \textbf{1.475 (0.0054)}\\
\addlinespace
\multicolumn{7}{@{}l}{\emph{Sources $K$, fixed $\sum_k n_k=2048$}} \\
4 & 1.486 (0.0074) & 1.487 (0.006) & 1.489 (0.0066) & 1.538 (0.016)  & 1.484 (0.0074) & \textbf{1.48 (0.0064)}\\
16 & 1.482 (0.0054) & 1.487 (0.0066) & 1.493 (0.0073) & 1.58 (0.017)  & 1.488 (0.007) & \textbf{1.477 (0.0055)}\\
32 & 1.485 (0.0057) & 1.491 (0.0077) & 1.495 (0.0047) & 1.646 (0.029)  & 1.52 (0.0073) & \textbf{1.481 (0.0054)}\\
\bottomrule
\end{tabular}}
\end{table}

\begin{table}[t]
\centering\renewcommand{\baselinestretch}{1}\footnotesize
\renewcommand{\arraystretch}{1.1}
\caption{Binomial target response-mean prediction MSE.
Entries are means (MCSEs) from 20 paired replications.
Means and MCSEs are multiplied by $10^3$.
The Main row gives the reference setting for each grid.
Only the indicated factor varies within a grid.
DA denotes distribution alignment and NG denotes direct pooling without the geodesic constraint.
Boldface marks the smallest mean in each row.}
\label{tab:supp_binomial_mse}
\resizebox{\textwidth}{!}{%
\begin{tabular}{@{}lrrrrrr@{}}
\toprule
Setting & FedAvg & GroupDRO & Maximin & HFDG (DA) & HFDG (NG) & HFDG \\
\midrule
Main & 8.729 (1.3) & 11.75 (1.6) & 9.218 (1.2) & 15.18 (1.7)  & 7.166 (1.3) & \textbf{6.722 (1.1)}\\
\addlinespace
\multicolumn{7}{@{}l}{\emph{Clusters per source $n_k$}} \\
128 & 9.636 (1.1) & 11.34 (1.5) & 13.14 (1.7) & 29.14 (4.5)  & 8.8 (1.4) & \textbf{8.049 (1.2)}\\
512 & 9.376 (1.3) & 11.32 (1.6) & 11.39 (1.5) & 17.84 (2.4)  & 8.055 (1.2) & \textbf{7.648 (1)}\\
1024 & 8.563 (1.1) & 11.44 (1.5) & 11.44 (1.5) & 17.31 (2.8)  & 7.546 (1.1) & \textbf{7.274 (1)}\\
\addlinespace
\multicolumn{7}{@{}l}{\emph{Observations per cluster $m$}} \\
4 & 9.631 (1.3) & 11.71 (1.3) & 11.52 (1.5) & 15.94 (1.7)  & 7.932 (1.3) & \textbf{7.713 (1.2)}\\
12 & 8.235 (1.2) & 12.51 (1.6) & 9.731 (1.3) & 14.59 (1.5)  & 6.755 (1.2) & \textbf{6.298 (0.98)}\\
\addlinespace
\multicolumn{7}{@{}l}{\emph{Shared coordinates $c$}} \\
5 & 8.174 (0.91) & 10.72 (1.4) & 10.18 (1.3) & 15.61 (1.7)  & 7.311 (1.2) & \textbf{7.243 (0.96)}\\
6 & 5.91 (0.73) & 9.674 (1.2) & 9.53 (1.2) & 21.25 (2.9) & 5.83 (0.85) & \textbf{5.337 (0.71)} \\
7 & 8.576 (1.2) & 10.71 (1.2) & 8.915 (1.1) & 20.69 (3.1)  & 7.875 (1.3) & \textbf{7.012 (1.1)}\\
\addlinespace
\multicolumn{7}{@{}l}{\emph{Source dispersion $\tau$}} \\
0 & 2.406 (0.22) & 3.949 (0.43) & 3.54 (0.38) & 10.87 (1.3)  & 1.247 (0.092) & \textbf{1.198 (0.092)}\\
0.25 & 4.171 (0.5) & 5.883 (0.66) & 4.744 (0.48) & 11.41 (1.4)  & 2.706 (0.36) & \textbf{2.597 (0.32)}\\
0.75 & 15.08 (2.4) & 18.15 (2.5) & 15.43 (2.2) & 21.15 (2.5) & 13.8 (2.8)  & \textbf{12.68 (2.2)}\\
\addlinespace
\multicolumn{7}{@{}l}{\emph{Sources $K$, fixed $n_k=256$}} \\
4 & 9.461 (1.5) & 11.41 (1.8) & 11.07 (1.6) & 20.06 (2.5) & 7.551 (1.1)  & \textbf{7.387 (1)}\\
16 & 7.969 (1) & 11.43 (1.5) & 11.26 (1.4) & 15.58 (1.7)  & 6.418 (1.1) & \textbf{6.124 (0.96)}\\
32 & 7.534 (0.8) & 11.21 (1.6) & 11.6 (1.3) & 14.01 (2)  & 6.295 (1) & \textbf{6.032 (0.88)}\\
\addlinespace
\multicolumn{7}{@{}l}{\emph{Sources $K$, fixed $\sum_k n_k=2048$}} \\
4 & 9.541 (1.6) & 11.57 (1.7) & 11.48 (1.6) & 21.45 (2.5) & 7.796 (1.1) & \textbf{7.636 (1.2)} \\
16 & 8.332 (0.89) & 11.86 (1) & 12.98 (1.4) & 23.37 (3.6)  & 7.233 (1.2) & \textbf{6.868 (1.1)}\\
32 & 7.997 (0.92) & 12.03 (1.4) & 12.34 (1.3) & 25.1 (4.2) & 6.183 (0.73) & \textbf{6.001 (0.74)} \\
\bottomrule
\end{tabular}}
\end{table}

\begin{table}[t]
\centering\renewcommand{\baselinestretch}{1}\footnotesize
\renewcommand{\arraystretch}{1.1}
\caption{Poisson target response-mean prediction MSE.
Entries are means (MCSEs) from 20 paired replications.
The Main row gives the reference setting for each grid.
Only the indicated factor varies within a grid.
DA denotes distribution alignment and NG denotes direct pooling without the geodesic constraint.
Boldface marks the smallest mean in each row.}
\label{tab:supp_poisson_mse}
\resizebox{\textwidth}{!}{%
\begin{tabular}{@{}lrrrrrr@{}}
\toprule
Setting & FedAvg & GroupDRO & Maximin & HFDG (DA) & HFDG (NG) & HFDG \\
\midrule
Main & 4.068 (0.73) & 33.11 (24) & 4.033 (0.71) & 6.049 (1) & 3.181 (0.67) & \textbf{3.03 (0.54)}\\
\addlinespace
\multicolumn{7}{@{}l}{\emph{Clusters per source $n_k$}} \\
128 & 3.994 (0.61) & 7.395 (2) & 5.004 (0.85) & 11.21 (3.1)   & 3.226 (0.51) &\textbf{2.978 (0.42)}\\
512 & 4.727 (0.79) & 6.948 (1.3) & 4.941 (0.89) & 6.895 (1.6)  & 3.687 (0.7) & \textbf{3.399 (0.62)}\\
1024 & 4.202 (0.73) & 5.659 (1.5) & 4.964 (0.96) & 6.719 (1.3)  & 3.532 (0.68)& \textbf{3.276 (0.59)} \\
\addlinespace
\multicolumn{7}{@{}l}{\emph{Observations per cluster $m$}} \\
4 & 4.325 (0.78) & 32.15 (24) & 4.808 (0.89) & 6.362 (1.1)  & 3.535 (0.76) & \textbf{3.511 (0.64)}\\
12 & 3.882 (0.68) & 32.86 (23) & 3.974 (0.71) & 5.789 (0.98)  & 2.973 (0.58) & \textbf{2.854 (0.48)}\\
\addlinespace
\multicolumn{7}{@{}l}{\emph{Shared coordinates $c$}} \\
5 & 4.402 (0.72) & 6.054 (0.91) & 5.44 (1.1) & 6.006 (1)  & 3.358 (0.68) & \textbf{3.29 (0.63)}\\
6 & 3.093 (0.4) & 6.729 (1.3) & 4.671 (0.84) & 11.46 (4.8) & 2.476 (0.44) & \textbf{2.471 (0.49)} \\
7 & 4.459 (0.75) & 7.206 (2) & 4.56 (0.93) & 6.909 (1.1)  & 3.731 (0.86) & \textbf{3.412 (0.83)}\\
\addlinespace
\multicolumn{7}{@{}l}{\emph{Source dispersion $\tau$}} \\
0 & 2.589 (0.55) & 5.89 (1.9) & 0.9923 (0.11) & 3.313 (0.55) & 0.3047 (0.035) & \textbf{0.2954 (0.028)} \\
0.25 & 2.681 (0.48) & 14.02 (8.2) & 1.679 (0.24) & 3.656 (0.59)  & 0.9388 (0.14) & \textbf{0.9129 (0.13)}\\
0.75 & 6.933 (1.4) & 46.62 (36) & 7.823 (1.5) & 9.981 (2)  & 7.007 (1.6)& \textbf{6.674 (1.3)} \\
\addlinespace
\multicolumn{7}{@{}l}{\emph{Sources $K$, fixed $n_k=256$}} \\
4 & 4.76 (0.85) & 35.33 (24) & 4.917 (0.93) & 10.56 (2)  & 3.57 (0.77)& \textbf{3.227 (0.58)} \\
16 & 3.547 (0.59) & 13.97 (7.2) & 4.766 (0.87) & 6.044 (1)  & 3.055 (0.61)& \textbf{2.861 (0.51)} \\
32 & 3.376 (0.53) & 13.95 (7.3) & 5.283 (0.92) & 5.276 (0.96) & 2.949 (0.56)& \textbf{2.811 (0.46)}  \\
\addlinespace
\multicolumn{7}{@{}l}{\emph{Sources $K$, fixed $\sum_k n_k=2048$}} \\
4 & 4.793 (0.81) & 6.596 (0.97) & 4.957 (0.87) & 10.18 (1.6)  & 3.724 (0.87)& \textbf{3.556 (0.77)} \\
16 & 3.296 (0.52) & 6.658 (1.7) & 5.754 (1.1) & 6.925 (0.98)  & 2.943 (0.44)& \textbf{2.901 (0.36)} \\
32 & 3.672 (0.67) & 9.146 (3.2) & 5.588 (0.88) & 8.106 (1.3) & 3.22 (0.6)  & \textbf{3.032 (0.43)} \\
\bottomrule
\end{tabular}}
\end{table}

\subsubsection{Communication Accounting}
\label{sec:supp_communication}

For the Gaussian experiment in Figure~\ref{fig:simulation_communication}, we count all 64-bit values uploaded by \(K=8\) sources with \(p=8\) fixed-effect coordinates.
The fixed nonlinear basis allows each source to send its sufficient cross-products once.
HFDG-GLMMs and direct pooling use the same \(K(p+2)(p+3)/2=440\) values, so the difference in their log scores reflects aggregation at a fixed communication cost.
Distribution alignment uses 16 additional basis functions and transmits \(K\{(p+17)(p+18)/2+p+16\}=2792\) values.
FedAvg-GLMM sends $K(p+1)=72$ scalars, compared with $K(p+1)(p+2)/2=360$ for GroupDRO-GLMM and $K\{p+1+p(p+1)/2\}=360$ for Maximin-GLMM.
At eight bytes per value, the totals are 3520 bytes for HFDG-GLMMs and direct pooling, 576 for FedAvg-GLMM, 2880 each for GroupDRO-GLMM and Maximin-GLMM, and 22,336 for distribution alignment.

\clearpage

\subsubsection{Real-Data Studies}
\label{sec:supp_real_data}

In each study in Section~\ref{sec:real_data}, we hold out one domain at a time and fit generalized linear models, the case \(q=0\) of the GLMM.
Within each fold, the sources determine screening, imputation, standardization, and tuning.
For all feasible methods, target labels enter only the evaluation of prediction loss and, for binary labels, the area under the receiver operating characteristic curve (AUC).
The oracle benchmark, Best Single Source, also uses these labels to select a source.

We anchor the common coordinates by variable name and measurement unit.
Following Section~\ref{subsec:hfdg_glmms_estimator}, we jointly estimate the source maps and geodesic patch and then compute the restricted barycenter.
Both steps use weights \(w_k=N_k/\sum_{j=1}^K N_j\), where \(N_k\) is the sample size in source \(k\).
At deployment, the information matching procedure in Section~\ref{subsec:target_deployment} uses only target features to estimate the map \(\widehat\delta_0\) and the location \(\widehat\theta_0\) on the fixed patch \(\widehat\Gamma\).

\paragraph{GTEx v8.}
The GTEx Analysis v8 matrix from the \textcite{gtex2020atlas} reports median gene expression in transcripts per million (TPM).
We transform each expression value \(x\) to \(\log(1+x)\) and retain the 6,000 genes with the largest variance across ten fixed reference tissues.
These tissues are Adipose--Subcutaneous, Artery--Aorta, Brain--Cortex, Colon--Transverse, Heart--Left Ventricle, Liver, Lung, Muscle--Skeletal, Skin--Sun Exposed, and Whole Blood.
For each gene, the ten reference expression levels serve as features and expression in the tissue of interest is the label.
In turn, we hold out each of eight additional tissues as the target and use the other seven as sources.
Each gene contributes one observation per tissue, and we evaluate prediction by mean squared error.

\paragraph{eICU-CRD demo v2.0.1.}
The public eICU demo described by \textcite{johnson2021eicudemo} contains 2,520 intensive care unit (ICU) stays.
The availability of each measurement depends on whether the unit has the corresponding recording interface.
Each of the eight ICU types with at least 40 eligible stays defines a domain, and the label is in-hospital mortality.
The 25 first-day candidate variables include age, sex, neurologic measures, medication and ventilation indicators, comorbidities, elective surgery, readmission, arterial oxygen partial pressure (\(\mathrm{PaO}_2\)), fraction of inspired oxygen (\(\mathrm{FiO}_2\)), ejection fraction, creatinine, and admission weight.
Negative reserved codes are treated as missing.

Let \(X_{kij}\) denote the value of candidate variable \(j\) for stay \(i\) among the \(N_k\) stays of unit type \(k\).
Using \(\mathbf 1\) for the indicator function, we include variable \(j\) in the local panel if
\[
\frac{1}{N_k}\sum_{i=1}^{N_k}
\mathbf{1}\{X_{kij}\ \text{is observed}\}\geq 0.20.
\]
Within each fold, we use source medians and scales for the variables matched by name and unit.
At deployment, we apply the same availability rule to the observed target features and use the resulting panel for information matching as described in Section~\ref{subsec:target_deployment}.

\begin{table}[t]
\centering
\caption{Measurement panels across eight held-out eICU unit types.
Within each fold, the Jaccard overlap of two source panels is the size of their intersection divided by the size of their union.}
\label{tab:supp_eicu_panels}
\begin{tabular}{lc}
\toprule
Quantity & Observed range\\
\midrule
Source-panel dimension & 21--25\\
Target-panel dimension & 21--25\\
Common source anchors & 21\\
Mean pairwise source-panel overlap & 0.917--0.928\\
\bottomrule
\end{tabular}
\end{table}

\paragraph{MEPS HC-243.}
The \textcite{meps2022hc243} reports data for 22,431 individuals in the 2022 Full-Year Consolidated Public Use File.
The four Census regions define the domains, and the label indicates whether a person had any emergency room expenditures during the year.
Features include demographics, family income, poverty category, selected chronic conditions, employment, insurance, and self-rated physical and mental health.
We treat negative reserved codes as missing and estimate medians for imputation and scales for standardization from the sources in each fold.
We report log loss as the primary measure and AUC as the secondary measure.
Because all four regions use the same questionnaire, this study primarily assesses transfer under distribution shift with shared features.

\renewcommand{\arraystretch}{0.97}
\begin{table}[t]
\centering
\caption{Prediction in held-out domains with the original features.
Entries are means across folds with standard errors in parentheses.
We report MSE for GTEx and log loss and AUC for eICU and MEPS.
Boldface marks the best mean among feasible methods.}
\label{tab:supp_real_natural}
\resizebox{\columnwidth}{!}{
\begin{tabular}{llcc}
\toprule
Dataset & Method & Prediction loss & AUC\\
\midrule
GTEx v8
& FedAvg-GLMM & 0.9625 (0.1262) & --\\
& GroupDRO-GLMM & 1.5249 (0.1478) & --\\
& Maximin-GLMM & 1.0979 (0.1146) & --\\
& HFDG (distribution alignment) & 0.9534 (0.1258) & --\\
& HFDG (no geodesic) & 0.9625 (0.1262) & --\\
& HFDG (unanchored chart) & \textbf{0.9441 (0.1243)} & --\\
& HFDG-GLMMs & \textbf{0.9441 (0.1243)} & --\\
\addlinespace
eICU-CRD demo
& FedAvg-GLMM & 0.2884 (0.0176) & 0.7212 (0.0362)\\
& GroupDRO-GLMM & 0.3079 (0.0101) & 0.7108 (0.0364)\\
& Maximin-GLMM & 0.2914 (0.0144) & 0.7158 (0.0362)\\
& HFDG (distribution alignment) & 0.2691 (0.0141) & 0.7460 (0.0339)\\
& HFDG (no geodesic) & 0.2722 (0.0139) & 0.7463 (0.0332)\\
& HFDG (unanchored chart) & 0.2733 (0.0152) & 0.7207 (0.0398)\\
& HFDG-GLMMs & \textbf{0.2666 (0.0139)}
& \textbf{0.7504 (0.0343)}\\
\addlinespace
MEPS HC-243
& FedAvg-GLMM & 0.3675 (0.0076) & 0.6916 (0.0178)\\
& GroupDRO-GLMM & 0.3676 (0.0077) & 0.6911 (0.0179)\\
& Maximin-GLMM & 0.3680 (0.0078) & 0.6901 (0.0182)\\
& HFDG (distribution alignment) & 0.3675 (0.0077) & 0.6907 (0.0176)\\
& HFDG (no geodesic) & 0.3677 (0.0076) & 0.6907 (0.0177)\\
& HFDG (unanchored chart) & 0.3675 (0.0077) & 0.6907 (0.0176)\\
& HFDG-GLMMs & \textbf{0.3674 (0.0076)}
& \textbf{0.6918 (0.0177)}\\
\midrule
\multicolumn{4}{l}{\textit{Target-oracle benchmark}}\\
GTEx v8 & Best Single Source & 0.8737 (0.1103) & --\\
eICU-CRD demo & Best Single Source & 0.2693 (0.0137) & 0.7607 (0.0291)\\
MEPS HC-243 & Best Single Source & 0.3679 (0.0077) & 0.6895 (0.0172)\\
\bottomrule
\end{tabular}}
\end{table}
\renewcommand{\arraystretch}{0.96}

\paragraph{Fitting and comparison methods.}
We select the patch dimension \(r\in\{1,2\}\) by holding out one source at a time within each outer training fold.
We repeat preprocessing and tuning within each inner fold.

FedAvg-GLMM averages source coefficients with sample-size weights.
GroupDRO-GLMM minimizes the worst source risk, and Maximin-GLMM uses the convex-hull aggregation criterion in Section~\ref{sec:supp_comparison_methods}.
HFDG (distribution alignment) uses marginal centering and scaling for feature adaptation and retains geometric aggregation.
HFDG (no geodesic) retains the learned feature maps and directly pools the adapted local parameters with weights $w_k$.
The unanchored variant matches coefficients by position across sites.
All ablations use the tuning values selected for HFDG-GLMMs.

Using the means in Table~\ref{tab:supp_real_natural}, we report in Table~\ref{tab:supp_real_mean_differences} the differences in prediction loss between HFDG-GLMMs and each of FedAvg-GLMM, distribution alignment, and direct pooling.

\begin{table}[t]
\centering
\caption{Differences in reported mean losses.
Each entry subtracts the comparator's mean loss from that of HFDG-GLMMs.
Alignment denotes distribution alignment, and direct pooling denotes HFDG without the geodesic constraint.}
\label{tab:supp_real_mean_differences}
\small
\begin{tabular}{lrrr}
\toprule
Dataset & FedAvg-GLMM & Alignment & Direct pooling\\
\midrule
GTEx v8 & $-0.0184$ & $-0.0093$ & $-0.0184$\\
eICU-CRD demo & $-0.0218$ & $-0.0025$ & $-0.0056$\\
MEPS HC-243 & $-0.0001$ & $-0.0001$ & $-0.0003$\\
\bottomrule
\end{tabular}
\end{table}

\begin{table}[t]
\centering
\caption{Sensitivity to the minimum fraction of stays with a recorded measurement in eICU.
Entries give mean log loss with AUC in parentheses.}
\label{tab:supp_eicu_sensitivity}
\begin{tabular}{lccc}
\toprule
Method & 0.10 & 0.20 & 0.30\\
\midrule
FedAvg-GLMM & 0.2900 (0.728) & 0.2884 (0.721) & 0.2848 (0.722)\\
HFDG (distribution alignment)& 0.2683 (0.750) & 0.2691 (0.746) & 0.2688 (0.751)\\ 
HFDG (no geodesic) & 0.2714 (0.752) & 0.2722 (0.746) & 0.2715 (0.746)\\
HFDG-GLMMs & 0.2666 (0.751) & 0.2666 (0.750) & 0.2662 (0.756)\\
\bottomrule
\end{tabular}
\end{table}

\begin{figure}[t]
\centering
\includegraphics[width=0.92\textwidth]{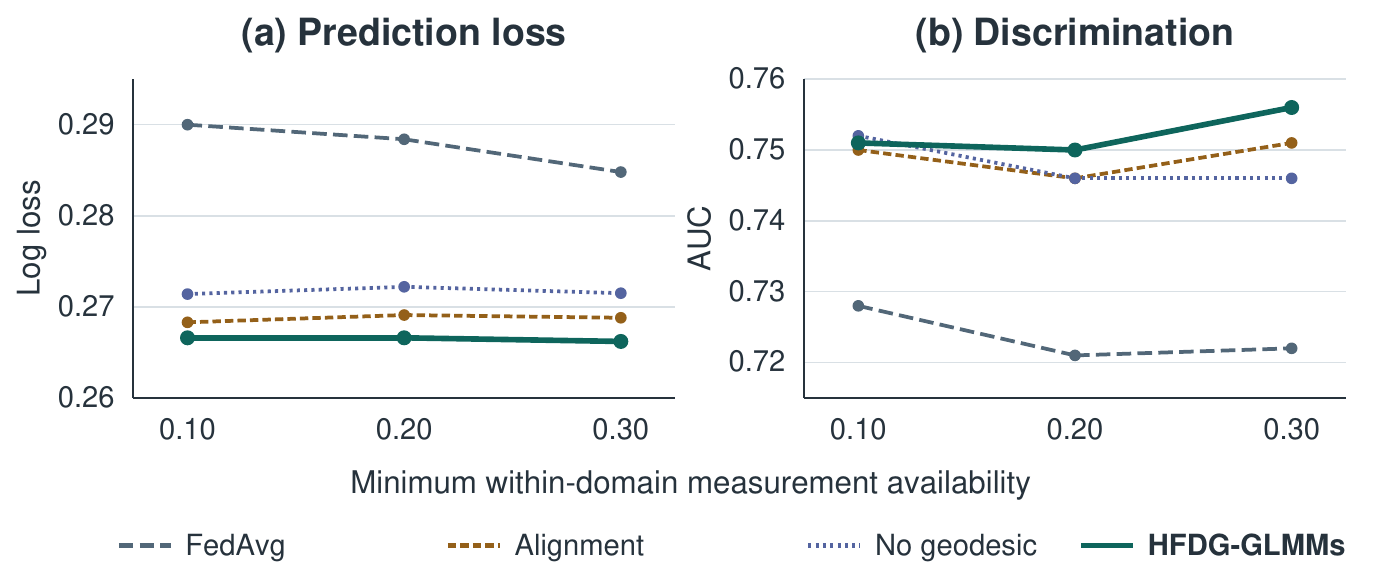}
\caption{Sensitivity to the minimum local measurement availability used to define the eICU panels.
Points are the fold means in Table~\ref{tab:supp_eicu_sensitivity}.
Alignment denotes distribution alignment.}
\label{fig:supp_eicu_sensitivity}
\end{figure}

The value of matching features by name and unit depends on how the domains record their features.
In GTEx, where the ten reference tissues are common to all domains, matching by position gives the same mean error as matching by name.
HFDG-GLMMs lowers mean squared error by 0.0184 relative to direct pooling and by 0.0093 relative to distribution alignment.
In eICU, where panels differ, matching by name and unit raises mean AUC from 0.7207 to 0.7504 and lowers mean log loss from 0.2733 to 0.2666.
HFDG-GLMMs has the lowest mean log loss and highest mean AUC among feasible methods in both eICU and MEPS, with small differences across methods in MEPS.

To assess sensitivity to the eICU panel definition, we vary the minimum fraction of stays with a recorded measurement from 0.20 in the main analysis to 0.10 and 0.30.

\begin{table}[t]

\centering
\caption{Prediction loss under controlled representation changes with labels from the original data.
Entries are leave-one-domain-out means with standard errors in parentheses.}
\label{tab:supp_real_controlled}
\small
\begin{tabular}{lccc}
\toprule
Method & GTEx v8 & eICU demo & MEPS HC-243\\
\midrule
FedAvg-GLMM & 1.0172 (0.1312) & 0.3342 (0.0239) & 0.3721 (0.0076)\\
GroupDRO-GLMM & 1.5249 (0.1478) & 0.3079 (0.0101)
& \textbf{0.3676 (0.0077)}\\
Maximin-GLMM & 1.1501 (0.1151) & 0.3099 (0.0158) & 0.3703 (0.0079)\\
HFDG (distribution alignment) & 1.8399 (0.3648) & 0.3288 (0.0218)
& 0.4162 (0.0121)\\
HFDG (no geodesic) & 1.0172 (0.1312) & 0.2835 (0.0099) & 0.3746 (0.0069)\\
HFDG (unanchored chart) & 1.8587 (0.3763) & 0.3330 (0.0231)
& 0.4149 (0.0134)\\
HFDG-GLMMs & \textbf{0.9531 (0.1304)} & \textbf{0.2724 (0.0127)}
& 0.3682 (0.0077)\\
\midrule
\multicolumn{4}{l}{\textit{Target-oracle benchmark}}\\
Best Single Source & 0.9124 (0.1344) & 0.2724 (0.0128) & 0.3693 (0.0077)\\
\bottomrule
\end{tabular}
\end{table}

\begin{figure}[t]
\centering
\includegraphics[width=0.92\textwidth]{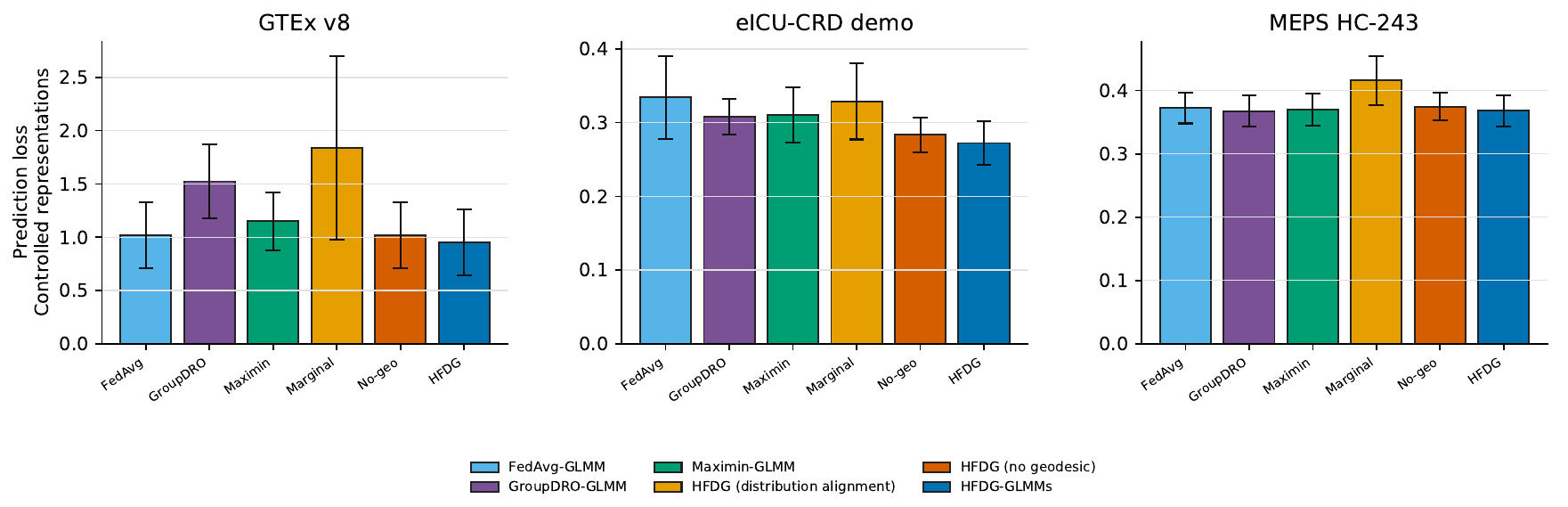}
\caption{Prediction loss under controlled representation changes for feasible procedures.
Bars are fold means and error bars are descriptive 95\% Student-\(t\) intervals.}
\label{fig:supp_real_controlled}
\end{figure}

In Table~\ref{tab:supp_eicu_sensitivity} and Figure~\ref{fig:supp_eicu_sensitivity}, HFDG-GLMMs has the lowest mean log loss at all three panel thresholds.
Across these definitions of the clinical panel, mean log loss ranges from 0.2662 to 0.2666 and mean AUC from 0.750 to 0.756.

To isolate the effect of changing the representation, we transform each source's coefficient coordinates while keeping the labels and domain splits fixed.
For source \(k\), the coordinate transformation \(T_k=O_k S_k\) combines an orthogonal rotation \(O_k\) with a diagonal scaling matrix \(S_k\) whose entries range from 0.60 to 1.60.
We set the seed by source identity and perturb one source by adding an orthogonal vector of norm 1.5 times the median source coefficient norm.
We fix the transformations before evaluating the held-out targets.
HFDG-GLMMs estimates an inverse map from source summaries, while distribution alignment adjusts each coordinate's scale.

Table~\ref{tab:supp_real_controlled} and Figure~\ref{fig:supp_real_controlled} show that under these transformations, HFDG-GLMMs reduces mean loss relative to FedAvg-GLMM by 6.3\% in GTEx, 18.5\% in eICU, and about 1\% in MEPS.
It has the lowest mean loss among feasible methods in GTEx and eICU.
In MEPS, GroupDRO-GLMM has a mean log loss of 0.3676 and HFDG-GLMMs a mean log loss of 0.3682.
In all three studies, HFDG-GLMMs improves on both distribution alignment and direct pooling.

\renewcommand{\arraystretch}{1}

\end{document}